\documentclass[10pt,twocolumn]{article}

\usepackage[letterpaper,margin=0.72in,columnsep=0.25in]{geometry}
\usepackage[T1]{fontenc}
\usepackage{amsmath}
\usepackage{newtxtext,newtxmath}
\usepackage{array}
\usepackage{booktabs}
\usepackage{caption}
\usepackage{graphicx}
\usepackage{multirow}
\usepackage{placeins}
\usepackage{stfloats}
\usepackage{float}
\usepackage{siunitx}
\usepackage{titlesec}
\usepackage{xcolor}
\usepackage{url}
\usepackage[numbers,sort&compress]{natbib}
\usepackage[hidelinks]{hyperref}
\usepackage{orcidlink}

\hypersetup{
  pdftitle={Propagation-Guided Residual Learning from Sparse Measurements for Indoor Path-Loss Maps across Unseen Frequencies and Antennas},
  pdfauthor={Dinanath Padhya, Pankaj Bhatt},
  pdfkeywords={domain generalization, indoor path loss, radio map estimation, residual learning, sparse measurements}
}

\titleformat{\section}{\large\bfseries}{\thesection.}{0.5em}{}
\titleformat{\subsection}{\normalsize\bfseries}{\thesubsection.}{0.5em}{}
\titleformat{\paragraph}[runin]{\normalsize\itshape}{}{0em}{}[.]
\titlespacing*{\section}{0pt}{10pt plus 2pt minus 2pt}{4pt plus 1pt minus 1pt}
\titlespacing*{\subsection}{0pt}{8pt plus 2pt minus 2pt}{3pt plus 1pt minus 1pt}
\titlespacing*{\paragraph}{0pt}{5pt plus 1pt minus 1pt}{0.5em}

\begin{document}

\twocolumn[
\begin{@twocolumnfalse}
\begin{center}
  {\LARGE\bfseries Propagation-Guided Residual Learning from Sparse Measurements for Indoor Path-Loss Maps across Unseen Frequencies and Antennas\par}
  \vspace{0.9em}
  {\large Dinanath Padhya\,\orcidlink{0009-0008-2259-4790}\textsuperscript{1,2,*},\quad Pankaj Bhatt\,\orcidlink{0009-0007-7934-2669}\textsuperscript{1,2}\par}
  \vspace{0.45em}
  {\normalsize\textit{Thapathali Campus, Institute of Engineering, Tribhuvan University, Kathmandu, Nepal}\par}
\end{center}
\vspace{0.4em}
\noindent\rule{\textwidth}{0.5pt}
\vspace{0.35em}
\noindent\textbf{Abstract}\par
\vspace{0.25em}
\noindent\small Learned indoor path-loss predictors can lose accuracy when the frequency or antenna changes after training. This paper proposes propagation-guided residual learning from sparse measurements. On each new map, a sparse set of measured pixels (anchors) refits a simple propagation model, the prior, and a learner trained on other maps, then frozen, predicts only the remaining error, the residual. WallPath-PI, introduced here, implements this idea with a multi-wall prior and extremely randomized trees (ExtraTrees). Learners that predict the residual or the path loss directly are compared, with identical inputs, on five unseen buildings of the 2025 International Conference on Acoustics, Speech and Signal Processing (ICASSP) benchmark, at 1\% anchors. For unseen frequencies, or unseen frequencies and antennas, the residual target lowers the root-mean-square error (RMSE) of ExtraTrees by 13--32\% with the multi-wall prior and 29--55\% with a log-distance prior, and that of a U-Net by 28--38\%. With the frequency and antenna unchanged, it gives ExtraTrees no advantage, and raises the error of a random forest in both cases. A new frequency or antenna shifts the path loss of a whole map. A frozen direct learner misses this shift, whereas the refitted prior takes it from the anchors. This explains most of the ExtraTrees gain. In ablations, the gain depends on inputs built from the anchor residuals, not on the multi-wall prior, and explicit wall inputs lower RMSE by only 1--5\%. These results favor refitting a simple prior at each new site and letting a suitable frozen learner predict the residual.\par
\vspace{0.45em}
\noindent\textbf{Keywords:} domain generalization; indoor path loss; radio map estimation; residual learning; sparse measurements\par
\vspace{0.35em}
\noindent\rule{\textwidth}{0.5pt}
\vspace{0.7em}
\end{@twocolumnfalse}
]

\section{Introduction}
\label{sec:introduction}
\begin{figure*}[b]
\vspace{-4pt}
\noindent\rule{0.35\textwidth}{0.4pt}\par
\vspace{3pt}
{\footnotesize
\noindent\textsuperscript{*}Corresponding author.\par
\noindent\textsuperscript{1}These authors contributed equally to this work.\par
\noindent\textsuperscript{2}BE in Electronics, Communication and Information Engineering.\par
\noindent Accepted for publication in \textit{Physical Communication} (Elsevier) on 21 December 2026. This is the author-accepted manuscript. \copyright~2026. This manuscript version is made available under the CC~BY-NC-ND~4.0 license (\url{https://creativecommons.org/licenses/by-nc-nd/4.0/}).\par}
\end{figure*}

An indoor path-loss map gives the attenuation from one transmitter to every receiver location in a building at a given carrier frequency and antenna configuration. Such maps inform coverage planning, transmitter placement, and interference assessment, but they are hard to predict because the transmitter--receiver distance explains only part of indoor path loss. Walls, floors, and building materials attenuate the signal, and the loss at a location also changes with the antenna, the carrier frequency, and the placement of both terminals~\cite{itu_r_p1238_13_2025,romero_kim_2022_radio_map_estimation}.

Dense measurement campaigns and site-specific simulation are costly. Multi-wall models~\cite{motley_keenan_1988_multiwall,itu_r_p1238_13_2025} are cheap and interpretable, but their shared wall coefficients leave spatially structured error (Section~\ref{sec:related-work}). Learned predictors, such as convolutional networks and completion autoencoders, produce or complete maps quickly once trained~\cite{levie_2021_radiounet,teganya_romero_2022_deep_completion,sallouha_2024_rem_unet}. Their accuracy under the conditions seen in training, however, does not show how they behave when the building, the frequency, the antenna, or the measurement environment changes.

The First Indoor Pathloss Radio Map Prediction Challenge of the 2025 IEEE International Conference on Acoustics, Speech and Signal Processing (ICASSP) makes this question testable~\cite{bakirtzis_2025_indoor_challenge}. Its Task~1 evaluates unseen building layouts, Task~2 adds unseen carrier frequencies, and Task~3 adds unseen antenna configurations. A learner fitted at one frequency and antenna can be accurate there and still fail when either changes, whereas an analytic model refitted to sparse measurements on the new map follows the change but leaves much of the error unexplained. This work asks how the prediction should be divided between a component that adapts to each target map from sparse measurements and a learned component that stays fixed.

Propagation-guided residual learning from sparse measurements, the approach proposed in this work, uses an analytic propagation prior as the adaptive component and a learner as the fixed one. On every map, a small set of measured pixels, the anchors, refits the prior, and the learner, trained on source maps, predicts only the residual between the path loss and that prior. On a new target map, the anchors refit the prior and recompute the anchor-derived inputs, and the learner is applied without any parameter update (frozen transfer). Each part of this formulation has been used before. Residual learning on calibrated propagation baselines has been applied to measured indoor path loss~\cite{lopez_ramirez_2026_physics_guided}, recent studies learn residuals over analytic priors and test them zero-shot at unseen carrier frequencies~\cite{hussain_2026_zero_shot_frequency,hu_2026_hybrid_residual_surrogate}, and radio maps are routinely reconstructed from sparse measurements~\cite{teganya_romero_2022_deep_completion,feng_2025_saipp_net}. In those residual models, however, the prior is calibrated once on training data or computed from physics alone, and the sparse-measurement methods predict the path loss directly. The formulation here differs from all of them by refitting the prior to the measurements of each target map while keeping the residual learner frozen. Earlier studies also leave open whether predicting the residual is itself what lets a frozen learner transfer to unseen frequencies and antennas. The cited works compare models that use the prior with models that do not~\cite{hussain_2026_zero_shot_frequency,hu_2026_hybrid_residual_surrogate}, so the inputs change together with the prediction target, and the effect of the target alone is not known.

This work compares residual prediction with direct prediction of the path loss in pairs of learners that receive the same inputs and training pixels. The pairs cover two propagation priors, a multi-wall and a log-distance model, and two learner families, extremely randomized trees (ExtraTrees) and a U-Net, with a random forest as a third learner. WallPath-PI, the implementation introduced here, combines the multi-wall prior with an ExtraTrees residual learner. The log-distance and U-Net pairs, a bias correction of the direct ensembles on the multi-wall inputs, an ablation of the inputs that carry the anchor residuals, and a removal of the explicit wall inputs act as controls. An independent set of measurements at 3.5~GHz~\cite{perdomo_reyes_2026_path_loss_dataset} shows how the methods compare when every model is refitted instead of transferred. This work makes three contributions:
\begin{itemize}
    \item A formulation of frozen transfer in which sparse measurements refit a propagation prior on each target map and an unchanged learner predicts only the residual, with its implementation WallPath-PI (Section~\ref{sec:methodology}).

    \item Evidence that the prediction target drives the transfer gain. With identical inputs, the residual target lowers the root-mean-square error (RMSE) of ExtraTrees by 12.7--55.3\% and that of a U-Net by 27.8--38.1\% under unseen frequencies and antennas. The ExtraTrees gain holds in every held-out building and disappears when the frequency and antenna are unchanged (Sections~\ref{sec:rq1} and~\ref{sec:rq4}).

    \item An error decomposition and ablations that show where the gain comes from and what it depends on. For ExtraTrees, most of the gain comes from map-level offsets, which the refitted prior removes. In the multi-wall ablation, the gain depends strongly on the inputs that carry the anchor residuals. It does not need the multi-wall prior, explicit wall inputs lower RMSE by only 1.4--4.6\%, and a random forest does not benefit (Sections~\ref{sec:frozen-inference} and~\ref{sec:rq2}--\ref{sec:rq4}).
\end{itemize}
\section{Related Work}
\label{sec:related-work}

Indoor propagation models range from compact empirical expressions to site-specific simulation. Recommendation P.1238 of the International Telecommunication Union Radiocommunication Sector (ITU-R) summarizes factors that affect indoor propagation, such as frequency, building materials, antennas, and terminal placement~\cite{itu_r_p1238_13_2025}. Multi-wall models add explicit losses for crossed walls and floors to a distance-dependent term. Motley and Keenan fitted a per-floor attenuation factor to a log-distance law~\cite{motley_keenan_1988_multiwall}, and ITU-R P.1238 notes that several indoor models account for attenuation through multiple walls and floors~\cite{itu_r_p1238_13_2025}. Their parameters are interpretable and can be calibrated from limited measurements, but shared wall coefficients and unmodeled multipath leave structured residual error. The simplest way to turn sparse measurements into a map is interpolation. Inverse-distance weighting (IDW) estimates each location from nearby samples with distance-decaying weights~\cite{shepard_1968_interpolation}, which needs no training but ignores the building geometry. Kriging instead interpolates the deviations of the measurements from a mean, which can be derived from a propagation model~\cite{romero_kim_2022_radio_map_estimation}. The multi-wall residual-IDW baseline of Section~\ref{sec:sparse-residual-representation} has the same form, with the refitted multi-wall model as the mean and IDW as the interpolator.

Learned propagation models range from regressors on measured features to networks that predict whole maps. Zhang et al. examined machine-learning path-loss prediction and ways to expand scarce measurement data~\cite{zhang_2019_path_loss_ml}, and a recent survey reviews such methods for outdoor and indoor prediction and classifies them as model-based, data-driven, or hybrid~\cite{vasudevan_yuksel_2024_ml_propagation_survey}. At the map level, RadioUNet predicts path loss with a fast convolutional network conditioned on the radio environment~\cite{levie_2021_radiounet}, and REM-U-Net develops U-Net-based prediction of radio-environment maps further~\cite{sallouha_2024_rem_unet}. Other methods reconstruct maps from incomplete measurements, among them deep completion autoencoders~\cite{teganya_romero_2022_deep_completion} and the interpolation, matrix and tensor completion, kernel, and deep-learning estimators of spectrum cartography~\cite{romero_kim_2022_radio_map_estimation}. SAIPP-Net, designed for sampling-assisted reconstruction, combines a U-Net-based predictor with sampling-aware training and a strategy for selecting informative measurement locations~\cite{feng_2025_saipp_net}.

Entries to the ICASSP indoor challenge target generalization across unseen layouts, frequencies, and antennas, and the three discussed here predict the dense map directly from inputs that include physical quantities. Cisse et al. use a ResUNet with physics-informed input features~\cite{cisse_2025_generalizable_indoor}. IPP-Net, a U-Net trained on ray-tracing data, receives a propagation-model path-loss map and the frequency band as additional input channels~\cite{feng_2025_ipp_net}, and TransPathNet refines a coarse transformer-based prediction in a second stage~\cite{li_2025_transpathnet}.

Residual formulations give part of the prediction to a propagation model instead. L\'{o}pez-Ram\'{i}rez et al. calibrated large-scale propagation baselines and learned the remaining error from geometry-aware descriptors, under nested spatial validation, on measured indoor path loss in five frequency bands~\cite{lopez_ramirez_2026_physics_guided}, which makes their work a close methodological precedent for the formulation proposed here. Two recent studies learn a neural residual over an analytic prior evaluated at the query frequency and report zero-shot results at unseen carrier frequencies, one across ray-traced scenes~\cite{hussain_2026_zero_shot_frequency} and the other over irregular terrain at one held-out frequency~\cite{hu_2026_hybrid_residual_surrogate}. Du et al. instead fit the residual between a ray-tracing-based prior and a few field measurements by Gaussian process regression for shore-to-ship links~\cite{du_2026_wekp_plp}. Transfer learning adapts the learned model itself, as in the work of Jaiswal et al., who fine-tuned a radio-map model learned in one indoor environment with a small amount of data from similar environments~\cite{jaiswal_2026_transfer_indoor}.

Because the ICASSP challenge varies the frequency and the antenna as well as the building~\cite{bakirtzis_2025_indoor_challenge}, it separates reconstruction on unseen buildings from frozen transfer to unseen frequencies and antennas. The independent 3.5~GHz measurements cover several scenarios and antenna configurations~\cite{perdomo_reyes_2026_path_loss_dataset} and so allow grouped splits, which keep each physical environment on one side of the split.

\begin{table*}[t]
\centering
\caption{Use of a propagation model and of measurements from the predicted map in related approaches and in this work.}
\label{tab:positioning}
\footnotesize
\setlength{\tabcolsep}{4pt}
\begin{tabular}{>{\raggedright\arraybackslash}p{4.6cm}>{\raggedright\arraybackslash}p{3.6cm}>{\raggedright\arraybackslash}p{1.8cm}>{\raggedright\arraybackslash}p{6.5cm}}
\toprule
Approach & Propagation model & Learned target & Adaptation to a new map or condition \\
\midrule
Multi-wall and log-distance models~\cite{motley_keenan_1988_multiwall,itu_r_p1238_13_2025} & Analytic & -- & Coefficients refitted to measurements \\
Interpolation (IDW)~\cite{shepard_1968_interpolation} & None & -- & Measurements interpolated \\
Kriging~\cite{romero_kim_2022_radio_map_estimation} & Mean from a propagation model & -- & Deviations of the measurements from the mean interpolated \\
Direct map predictors~\cite{levie_2021_radiounet,sallouha_2024_rem_unet} & None & Path loss & None; generalization from training data \\
Direct predictors with physics-informed inputs~\cite{cisse_2025_generalizable_indoor,feng_2025_ipp_net,li_2025_transpathnet} & Free-space or empirical path-loss map as input & Path loss & Frequency band or antenna pattern supplied as input \\
Sparse-measurement reconstruction~\cite{levie_2021_radiounet,teganya_romero_2022_deep_completion} & None & Path loss & Measurements supplied as network input \\
SAIPP-Net~\cite{feng_2025_saipp_net} & Empirical path-loss map as input & Path loss & Measurements supplied as input or used to fine-tune on each target map \\
Residual learning on measured indoor data~\cite{lopez_ramirez_2026_physics_guided} & Calibrated large-scale baseline & Residual & Baseline calibrated; learner spatially validated \\
Zero-shot residual learning~\cite{hussain_2026_zero_shot_frequency,hu_2026_hybrid_residual_surrogate} & Analytic, at the query frequency & Residual & Prior recomputed; learner unchanged \\
Prior with measurement-fitted residual~\cite{du_2026_wekp_plp} & Ray-tracing-based & Residual & Residual model fitted to a few measurements \\
Transfer learning~\cite{jaiswal_2026_transfer_indoor} & None & Radio map & Learned model fine-tuned with target-environment data \\
\midrule
This work & Analytic, refitted on every map & Residual\textsuperscript{a} & Prior refitted to sparse anchors and anchor features recomputed; learner frozen \\
\bottomrule
\end{tabular}

\vspace{2pt}
\begin{minipage}{\textwidth}\footnotesize \textsuperscript{a}Compared with direct learners that predict path loss from the same inputs.\end{minipage}
\end{table*}

Table~\ref{tab:positioning} compares these approaches by how they use a propagation model and measurements from the map being predicted. The formulation proposed here combines three choices that no cited approach makes together. Its analytic prior is refitted to the sparse measurements of every target map, its learner predicts only the residual of that prior, and the learner is never updated on target data. Unlike the zero-shot residual models~\cite{hussain_2026_zero_shot_frequency,hu_2026_hybrid_residual_surrogate}, the prior is calibrated on each target map instead of being computed from physics alone, so it can absorb levels specific to the building, frequency, and antenna. Unlike measurement-fitted residual models~\cite{du_2026_wekp_plp} and transfer learning~\cite{jaiswal_2026_transfer_indoor}, nothing learned is refitted on the target. Unlike kriging and residual interpolation, the residual is predicted by a learner trained on other maps and is not interpolated from the anchors alone. The learned estimators receive no explicit frequency-band or antenna identifier (Section~\ref{sec:sparse-residual-representation}), whereas IPP-Net and SAIPP-Net take the frequency band as an input channel~\cite{feng_2025_ipp_net,feng_2025_saipp_net} and other challenge entries encode the antenna pattern~\cite{cisse_2025_generalizable_indoor,li_2025_transpathnet}. The anchors are also placed at random, not selected as in SAIPP-Net~\cite{feng_2025_saipp_net}. The formulation thus combines known components, and this work tests it against direct learners on identical inputs. Because the cited studies differ in data, validation, adaptation, and measurement selection, their published results are not directly comparable with those reported here.
\section{Propagation-Guided Residual Learning}
\label{sec:methodology}

\begin{figure*}[tbp]
    \centering
    \includegraphics[width=\textwidth]{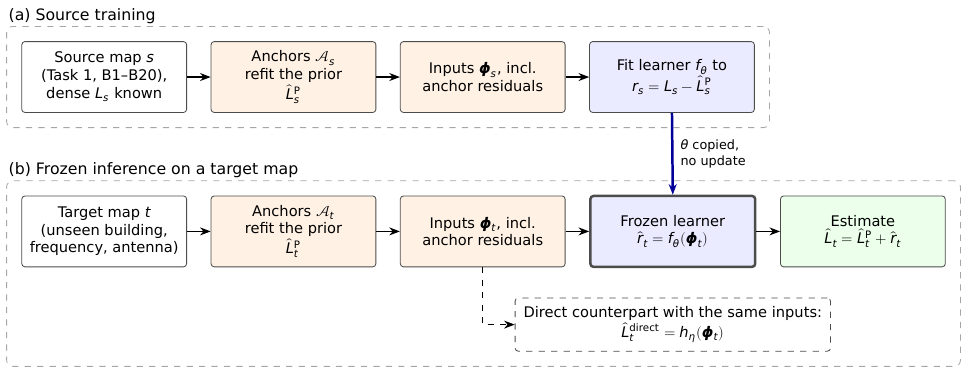}
    \caption{Propagation-guided residual learning from sparse measurements. (a) On each source map, the anchors refit the prior, and a learner is fitted to the residual of that prior. (b) On a target map, the anchors refit the prior and recompute the inputs, and the residual estimate of the frozen learner is added to the refitted prior. The direct counterpart predicts the path loss from the same inputs.}
    \label{fig:overview}
\end{figure*}

The proposed formulation combines an analytic propagation model, refitted on each map, with a learned regressor that corrects it. Figure~\ref{fig:overview} outlines it, and Table~\ref{tab:methods} lists the implementations compared in this work.

\subsection{Problem formulation}
\label{sec:problem-formulation}

Each map \(s\) describes one transmitter position in one building at a given carrier frequency and antenna. Let \(\Omega_s\) denote its valid receiver pixels and \(L_s(\mathbf{u})\) the dense path-loss field at \(\mathbf{u}\in\Omega_s\). Its transmitter location, carrier frequency, raster geometry, and wall-related channels are known. At inference time, measurements are revealed only on a sparse anchor set \(\mathcal{A}_s\subset\Omega_s\). From the scene information and \(\{L_s(\mathbf{a}):\mathbf{a}\in\mathcal{A}_s\}\), the task is to estimate \(L_s(\mathbf{u})\) over \(\Omega_s\). A map-specific propagation prior is first fitted to these anchors, and a learner trained on source maps, on which the dense path loss is known, then predicts the remaining error.

\subsection{Anchor-refitted propagation priors}
\label{sec:priors}

Let \(d_s(\mathbf{u})\) be the transmitter--receiver distance. The logarithmic distance feature is
\[
q_s(\mathbf{u})
=
10\log_{10}
\left(
\frac{\max\{d_s(\mathbf{u}),d_{\min}\}}{d_0}
\right),
\]
where \(d_0\) is the reference distance and \(d_{\min}\) prevents singular near-field values. Both priors are linear in a small set of regressors \(\mathbf{x}_s(\mathbf{u})\):
\[
\widehat{L}^{\mathrm{P}}_{s}(\mathbf{u})
=
b_s
+
\boldsymbol{\beta}_s^{\top}\mathbf{x}_s(\mathbf{u}).
\]
The log-distance prior \(\widehat{L}^{\mathrm{LD}}_{s}\) uses \(\mathbf{x}_s(\mathbf{u})=q_s(\mathbf{u})\). The multi-wall prior \(\widehat{L}^{\mathrm{MW}}_{s}\) adds, for each of \(J=3\) interface classes, the count \(c_{s,j}(\mathbf{u})\) of raster cells of class \(j\) crossed by the discrete Bresenham ray from the transmitter to \(\mathbf{u}\)~\cite{bresenham_1965_plotter}, so that
\[
\mathbf{x}_s(\mathbf{u})=[q_s(\mathbf{u}),c_{s,1}(\mathbf{u}),\ldots,c_{s,J}(\mathbf{u})]^{\top}.
\]
The coefficient of \(q_s\) acts as a path-loss exponent, and that of \(c_{s,j}\) is the additional loss per crossed cell of class \(j\). Both the intercept \(b_s\) and the coefficients \(\boldsymbol{\beta}_s\) are fitted to the anchors by ridge regression,
\begin{equation*}
\begin{aligned}
(b_s,\boldsymbol{\beta}_s)
&= \arg\min_{b,\boldsymbol{\beta}}
\sum_{\mathbf{a}\in\mathcal{A}_s}
\left[
L_s(\mathbf{a}) - b - \boldsymbol{\beta}^{\top}\mathbf{x}_s(\mathbf{a})
\right]^2 \\
&\qquad + \alpha\lVert\boldsymbol{\beta}\rVert_2^2 ,
\end{aligned}
\end{equation*}
in which \(\alpha\) is the ridge penalty and the intercept is not penalized. All dense-map experiments use \(d_0=1\)~m, \(d_{\min}=0.25\)~m, and \(\alpha=10^{-6}\). Each map's interface pixels are split into the three classes at the terciles of the sum of their absolute reflectance and transmittance values, so the classes measure interface strength and are not material labels (Supplementary Section~\ref{sec:supp-s1-1}). Because only the anchors enter the fit, the prior adapts to each source or target map without dense non-anchor labels. WallPath-PI uses the multi-wall prior, and the log-distance prior serves as a control for the form of the prior.

\subsection{Residual target and inputs}
\label{sec:sparse-residual-representation}

For a prior \(\widehat{L}^{\mathrm{P}}_{s}\), the residual at pixel \(\mathbf{u}\) is
\[
r_s(\mathbf{u})
=
L_s(\mathbf{u})
-
\widehat{L}^{\mathrm{P}}_{s}(\mathbf{u}),
\]
which is observed only at the anchors. For a query pixel \(\mathbf{u}\), inverse-distance weighting with weights \(w(\mathbf{u},\mathbf{a})\) that decrease with the raster distance between \(\mathbf{u}\) and \(\mathbf{a}\) gives
\[
\widetilde{r}_{s}^{\mathrm{IDW}}(\mathbf{u})
=
\frac{
\sum_{\mathbf{a}\in\mathcal{A}_s}
w(\mathbf{u},\mathbf{a})r_s(\mathbf{a})
}{
\sum_{\mathbf{a}\in\mathcal{A}_s}
w(\mathbf{u},\mathbf{a})
},
\]
and, for the multi-wall prior, the classical residual reconstruction
\[
\widehat{L}_{s}^{\mathrm{MW\text{-}IDW}}(\mathbf{u})
=
\widehat{L}_{s}^{\mathrm{MW}}(\mathbf{u})
+
\widetilde{r}_{s}^{\mathrm{IDW}}(\mathbf{u}).
\]
Besides this interpolated residual, the anchor context contains the residuals of the four nearest anchors, their raster distances from the query pixel, and the anchor density. The input vector is
\[
\boldsymbol{\phi}_s(\mathbf{u})
=
\left[
\boldsymbol{\phi}^{\mathrm{geo}}_s,
\boldsymbol{\phi}^{\mathrm{int}}_s,
\boldsymbol{\phi}^{\mathrm{base}}_s,
\boldsymbol{\phi}^{\mathrm{anchor}}_s
\right](\mathbf{u}).
\]
The geometric block holds the normalized receiver coordinates, the physical and logarithmic distance, the free-space path loss, the line-of-sight status, and the wall count and fraction. The interface block holds the class counts \(c_{s,j}\) and the reflectance and transmittance sums along the ray, the baseline block holds the fitted predictions, and the anchor block holds the anchor context. With the multi-wall prior, the baseline block holds the free-space, log-distance, multi-wall, and multi-wall residual-IDW predictions, and the anchor residuals are taken relative to \(\widehat{L}^{\mathrm{MW}}_{s}\), which gives 27 features in total. Six of them carry the anchor residuals, namely the interpolated residual, the four nearest-anchor residuals, and the multi-wall residual-IDW prediction, and they are referred to as the residual context. With the log-distance prior, the anchor residuals are taken relative to \(\widehat{L}^{\mathrm{LD}}_{s}\) and the two multi-wall channels are omitted, which leaves 25 features. A further control removes from these 25 the eight explicit wall and interface inputs, namely the line-of-sight status, the wall count and fraction, the three class counts, and the reflectance and transmittance sums, and keeps 17. Carrier frequency is not supplied as a categorical identifier. It reaches the inputs through the free-space path loss and through the supplied transmittance values, which vary with frequency and enter both the interface classes and the transmittance sums. No antenna identifier, radiation pattern, orientation, or polarization is supplied to the learned estimators. Supplementary Section~\ref{sec:supp-s1-2} gives the weighting rule and defines the complete feature sets.

\subsection{Residual and direct learners}
\label{sec:wallpath-residual-model}

A residual learner \(f_{\theta}\), with fitted parameters \(\theta\), is trained on the source maps to predict the residual from the inputs and adds its prediction to the prior:
\begin{equation*}
\widehat{r}_s(\mathbf{u}) = f_{\theta}\!\left(\boldsymbol{\phi}_s(\mathbf{u})\right),
\quad
\widehat{L}_{s}(\mathbf{u}) = \widehat{L}^{\mathrm{P}}_{s}(\mathbf{u}) + \widehat{r}_s(\mathbf{u}).
\end{equation*}
The distance and obstruction trend of each map is thus left to the refitted prior, and the learner models the structured error that remains. Its direct counterpart \(h_{\eta}\), with fitted parameters \(\eta\), uses the same learner, inputs, and training pixels, but predicts the path loss itself:
\[
\widehat{L}_{s}^{\mathrm{direct}}(\mathbf{u})
=
h_{\eta}
\left(
\boldsymbol{\phi}_s(\mathbf{u})
\right).
\]
Because the inputs include the fitted prior predictions, the direct learner sees the prior as well. By design, a residual--direct pair thus differs only in the prediction target and in whether the prior is added back, which separates the effect of the target from that of the inputs and the learner. Section~\ref{sec:implementations} states how closely each implemented pair follows this design.

\subsection{Frozen inference and map-level offsets}
\label{sec:frozen-inference}

For an unseen target map \(t\), the anchors refit \(\widehat{L}^{\mathrm{P}}_{t}\) and recompute the anchor-derived inputs \(\boldsymbol{\phi}_t\), and the source-trained learner is applied without any parameter update:
\[
\widehat{L}_{t}(\mathbf{u})
=
\widehat{L}^{\mathrm{P}}_{t}(\mathbf{u})
+
f_{\theta}
\left(
\boldsymbol{\phi}_t(\mathbf{u})
\right),
\]
where the parameters \(\theta\) remain fixed from Task~1 training, and the direct counterpart likewise predicts \(h_{\eta}(\boldsymbol{\phi}_t(\mathbf{u}))\). No dense target value outside the anchors is used before prediction.

Splitting the prediction this way also suggests why the prediction target can matter when the frequency or antenna changes. Suppose that the path loss of a target map exceeds that of a map with the same regressors and anchor locations by a constant \(\kappa\), as when the free-space loss grows with the carrier frequency, by 6.3~dB from 868~MHz to 1.8~GHz and by 12.1~dB from 868~MHz to 3.5~GHz. Because the intercept of the prior is not penalized, refitting the prior on the anchors shifts it by exactly \(\kappa\) and leaves its coefficients unchanged. The residual target and the interpolated and nearest-anchor residual inputs are then unchanged, so the prior carries the offset into the prediction. A direct learner must produce the offset from its inputs instead. For a learner trained at one frequency and antenna, that requires extrapolation, and tree ensembles in particular predict averages of training targets within regions of the input space seen in training~\cite{breiman_2001_random_forests,geurts_2006_extra_trees}. The complete residual prediction need not shift by exactly \(\kappa\), however, because its other inputs, such as the free-space path loss and the fitted prior and residual-IDW predictions, change with the offset, and real changes are not uniform over a map. Section~\ref{sec:rq2} measures how much of the transfer error is such an offset.

\subsection{Compared implementations}
\label{sec:implementations}

Table~\ref{tab:methods} lists the compared methods. WallPath-PI combines the multi-wall prior and its 27 inputs with an ExtraTrees residual learner~\cite{geurts_2006_extra_trees}. Four residual--direct pairs receive the same inputs and differ in the prediction target. WallPath-PI and Direct ExtraTrees share their training pixels and tree settings, and so do WallPath-RF and Direct RF, which use a random forest (RF)~\cite{breiman_2001_random_forests}, but the two members of each pair use different random seeds. With the 25 log-distance inputs, the residual and direct ExtraTrees also share the random seed and differ only in the target. A residual and a direct U-Net~\cite{ronneberger_2015_unet} take the 27 input features as rasters together with the anchor mask and are trained on the same source maps, with training durations selected separately on the source buildings (Supplementary Section~\ref{sec:supp-neural-protocol}). WallPath-Calibrated takes \(\widehat{L}_{s}^{\mathrm{MW\text{-}IDW}}\) as its fixed base instead and learns the remaining additive error with ExtraTrees from 22 features, which exclude the interpolated and nearest-anchor residual values but keep \(\widehat{L}_{s}^{\mathrm{MW\text{-}IDW}}\) as an input. The remaining methods in Table~\ref{tab:methods} are controls and baselines.

\begin{table*}[t]
\centering
\caption{Methods compared in the dense-map experiments. Prior is the refitted prior to which a residual learner adds its output, and Inputs is the number of input features. Matching letters (a--d) mark residual--direct pairs with the same inputs.}
\label{tab:methods}
\footnotesize
\setlength{\tabcolsep}{4pt}
\begin{tabular}{>{\raggedright\arraybackslash}p{4.8cm}>{\raggedright\arraybackslash}p{2.5cm}>{\raggedright\arraybackslash}p{1.9cm}>{\raggedright\arraybackslash}p{1.6cm}>{\centering\arraybackslash}p{1.1cm}>{\raggedright\arraybackslash}p{4.0cm}}
\toprule
Method & Prior & Learner & Target & Inputs & Role \\
\midrule
\multicolumn{6}{l}{\emph{Analytic and interpolation baselines}} \\
Log-distance prior & Log-distance & -- & -- & -- & Baseline \\
Multi-wall prior & Multi-wall & -- & -- & -- & Baseline \\
IDW & -- & -- & -- & -- & Interpolated anchor values \\
Multi-wall residual IDW & Multi-wall & -- & -- & -- & Prior plus interpolated residuals \\
\midrule
\multicolumn{6}{l}{\emph{Tree ensembles on the multi-wall inputs}} \\
WallPath-PI\textsuperscript{a} & Multi-wall & ExtraTrees & Residual & 27 & Proposed implementation \\
Direct ExtraTrees\textsuperscript{a} & -- & ExtraTrees & Path loss & 27 & Matched direct learner \\
WallPath-RF\textsuperscript{b} & Multi-wall & RF & Residual & 27 & Learner control \\
Direct RF\textsuperscript{b} & -- & RF & Path loss & 27 & Matched direct learner \\
WallPath-Calibrated & Multi-wall + residual IDW & ExtraTrees & Residual & 22 & Design variant \\
Direct RF/ExtraTrees + cross-fitted bias & -- & RF, ExtraTrees & Path loss & 27 & Map-level calibration control \\
\midrule
\multicolumn{6}{l}{\emph{ExtraTrees on the log-distance inputs}} \\
Log-distance residual ExtraTrees\textsuperscript{c} & Log-distance & ExtraTrees & Residual & 25 & Prior control \\
Log-distance direct ExtraTrees\textsuperscript{c} & -- & ExtraTrees & Path loss & 25 & Matched direct learner \\
Log-distance residual ExtraTrees, no wall inputs & Log-distance & ExtraTrees & Residual & 17 & Wall-input control \\
\midrule
\multicolumn{6}{l}{\emph{Neural models, separate implementation}} \\
Residual U-Net\textsuperscript{d} & Multi-wall & U-Net & Residual & 27 & Neural learner \\
Direct U-Net\textsuperscript{d} & -- & U-Net & Path loss & 27 & Matched direct learner \\
Direct U-Net + anchor bias & -- & U-Net & Path loss & 27 & Map-level calibration control \\
RadioUNet-S & -- & Two U-Nets & Path loss & 5 rasters & Reconstruction baseline \\
\bottomrule
\end{tabular}
\end{table*}
\section{Experimental Setup}
\label{sec:experimental-setup}

\subsection{Benchmark and sparse anchors}
\label{sec:dense-map-benchmark}

The dense-map experiments use the indoor path-loss maps released for the ICASSP 2025 challenge~\cite{bakirtzis_2025_indoor_challenge}, which cover 25 building layouts. Following the task labels of the release, Task~1 contains the Ant1-f1 maps, Task~2 adds Ant1-f2 and Ant1-f3, and Task~3 spans Ant1--Ant5 at f1--f3, for 1250, 3750, and 27\,750 maps in total. Frequencies f1, f2, and f3 are 868~MHz, 1.8~GHz, and 3.5~GHz, and Ant1--Ant5 are five antenna configurations with different radiation patterns, of which Ant1 is isotropic. Each map comes with its transmitter position, a dense path-loss target, and separate reflectance and transmittance channels, from which the features of Section~\ref{sec:sparse-residual-representation} are computed (Supplementary Sections~\ref{sec:supp-s1-1} and~\ref{sec:supp-s1-2}). A fixed split assigns buildings B1--B20 to training and B21--B25 to evaluation, which gives 1000/250, 3000/750, and 22\,200/5550 training/evaluation maps for Tasks~1--3 and keeps every building layout on one side of the split. This internal split replaces the unpublished blind-test geometries of the challenge, and because target anchors are revealed, absolute errors are not directly comparable with the official leaderboard. Frequencies f2 and f3 and antennas Ant2--Ant5 occur in the release but not in Task~1, so they are unseen in source training although they belong to the same benchmark.

\begin{sloppypar}
Task~1 is evaluated at anchor rates \(\rho\in\{0.005,0.01,0.05,0.10\}\). On each map, \(\max\{16,\lceil\rho\lvert\Omega_s\rvert\rceil\}\) anchors are drawn uniformly at random from the valid pixels \(\Omega_s\). Three seeds, 11, 22, and 33, referred to as anchor seeds, control the anchor masks, the subsampling of source pixels, and the randomization of the estimators, and for each seed all methods share the same anchor masks and the tree ensembles the same sampled source pixels. Only the anchor values are available during prediction, and dense non-anchor values are used only for scoring (Supplementary Section~\ref{sec:supp-s1-6}). Headline results use full-grid metrics, and non-anchor metrics are reported beside them. Table~\ref{tab:methods} lists the learned and classical methods~\cite{motley_keenan_1988_multiwall,shepard_1968_interpolation}, and Supplementary Section~\ref{sec:supp-s1-2} gives the fixed constants, the sampling of source pixels, the tree settings, and the range of the path-loss values.
\end{sloppypar}

\subsection{Development of WallPath-PI and its controls}
\label{sec:model-selection-history}

WallPath-PI was developed on the Task~1 maps of the source buildings. Two pilot studies compared residual learners by their mean per-map validation RMSE at \(0.5\%\) and \(1\%\) anchors with anchor seed~11, the first on buildings B1--B10 with B8 and B10 held out for validation and the second on B1--B15 with B7--B9 held out. The feature groups were defined by the residual design of Section~\ref{sec:sparse-residual-representation} and remained the same in all pilot and final runs. After the first runs on B1--B10, the capacity of the tree ensembles and the per-map limit on training pixels were increased without a grid or random search. The random-forest residual learner was enlarged from 30 to 100 trees, with its maximum depth raised from 14 to 18 and its minimum leaf size lowered from 2 to 1, and the pixel limit was raised from 500 to 1000 per map. An ExtraTrees residual learner with 150 trees of depth 20 was added at the same time. With these settings it was the most accurate of the three residual variants on B7--B9, at \(3.962\) and \(3.545\)~dB for \(0.5\%\) and \(1\%\) anchors. By comparison, the random-forest residual learner, which it also outperformed on B8 and B10, reached \(3.998\) and \(3.596\)~dB, and the third variant, reported here as WallPath-Calibrated, \(3.996\) and \(3.650\)~dB. The ExtraTrees residual learner became WallPath-PI, and the same settings were used for every tree ensemble in all reported dense-map experiments (Supplementary Section~\ref{sec:supp-s1-2}).

Buildings B16--B25 were not used until this configuration had been fixed, and the split of Section~\ref{sec:dense-map-benchmark} was formed then. Every learned dense-map estimator was fitted on the Task~1 maps of B1--B20 and evaluated on B21--B25, and the Task~2 and Task~3 maps of B1--B20 were not used. Preliminary Task~1 runs on B21--B25 preceded the final Task~1 and transfer experiments, which were planned with their results known. WallPath-PI kept its pilot configuration throughout, and the further comparators and controls, including those of Sections~\ref{sec:frozen-transfer-protocol}, \ref{sec:neural-protocol}, and~\ref{sec:rq3}, were added after these runs.

\paragraph{Retrospective controls}
\label{sec:retrospective-controls}
Two controls were completed last, after all other results were known. The log-distance direct ExtraTrees was introduced at that stage, and the log-distance residual learner without explicit wall inputs, first run for one anchor seed as an exploratory diagnostic, was extended to all three. The configurations, the metrics, and the six paired contrasts reported in Section~\ref{sec:results} were fixed before these last runs, and the comparison of the residual and direct log-distance learners is the primary contrast. Each control uses the same configuration as the log-distance residual learner, except for the prediction target or the set of inputs (Supplementary Section~\ref{sec:supp-retrospective-controls}).

\subsection{Frozen cross-task transfer}
\label{sec:frozen-transfer-protocol}

Transfer uses the three Task~1 models trained at \(\rho=0.01\), one per anchor seed, with their parameters frozen, on the B21--B25 maps of Tasks~2 and~3. Target anchors still refit the analytic prior and recompute the anchor-distance and interpolation features, but no dense target value outside the anchors is available before prediction (Supplementary Section~\ref{sec:supp-s1-3}).

The three log-distance controls of Section~\ref{sec:implementations} were trained on Task~1 with the same anchor masks, source pixels, tree settings, and random seeds as WallPath-PI. Because the log-distance residual learner keeps the explicit wall and interface inputs, it tests the form of the prior and not the removal of all wall-derived information.

Bias-corrected Direct RF and Direct ExtraTrees keep their frozen source-trained estimators and add a map-level bias, the mean observed-minus-predicted error over the anchors of the target map. The errors are cross-fitted over a fixed three-fold partition of the anchors, with the held-out anchors hidden when the priors and features used to predict them are recomputed, and the final prediction uses the complete anchor set. No estimator parameter is updated and no non-anchor value is used, so the control isolates map-level correction without retraining.

\subsection{Neural models}
\label{sec:neural-protocol}

The residual and direct U-Nets share a convolutional encoder--decoder~\cite{ronneberger_2015_unet}, the architecture behind RadioUNet and several methods reviewed in Section~\ref{sec:related-work}~\cite{levie_2021_radiounet,sallouha_2024_rem_unet,feng_2025_saipp_net,feng_2025_ipp_net}, and differ in their prediction target (Section~\ref{sec:implementations}). For the bias-corrected direct U-Net, the bias is the mean observed-minus-predicted error over all target anchors, without the cross-fitting used for the direct tree ensembles. RadioUNet-S adapts to the indoor maps the published RadioUNet variant that takes sparse measurements as an additional input~\cite{levie_2021_radiounet}, so its values are not directly comparable with those reported for RadioUNet on the outdoor RadioMapSeer dataset. The training duration of each neural model was chosen on the training buildings alone, as the epoch with the lowest validation error. With anchor seed~11, each model was trained on B1--B16 and validated on B17--B20 by the mean per-map non-anchor RMSE. This gave 36 epochs for the direct U-Net, 45 for the residual U-Net, and 40 and 68 for the two U-Nets of RadioUNet-S, and the final training on B1--B20 used these durations. All neural models are applied frozen to Tasks~2 and~3 with the same per-map \(1\%\) anchor masks as the tree ensembles, for seeds 11, 22, and 33 (Supplementary Section~\ref{sec:supp-neural-protocol}). Because the tree and neural results come from separate implementations, comparisons between the two groups are descriptive and not strictly paired.

\subsection{External measured 3.5~GHz data}
\label{sec:external-measured-protocol}

A separate pointwise experiment uses measured 3.5~GHz data~\cite{perdomo_reyes_2026_path_loss_dataset,perdomo_reyes_2025_osf_path_loss} from three indoor scenarios, each measured in two antenna configurations, with 2288 valid observations. Because the data are pointwise, all models are trained from scratch on this dataset, no ICASSP estimator is transferred, and spatial IDW is omitted for lack of reliable receiver coordinates. The features are log-distance, raw distance, and the counts of brick, wood, glass, and drywall walls, columns, and elevator obstructions, and the learned direct and residual estimators receive the same features. The multi-wall model uses log-distance and the structural counts and, like the log-distance model, is fitted on the source observations of each split. Evaluation uses four protocols: a random 80/20 split, leave-configuration-out, leave-scenario-out, and leave-scenario-out few-shot adaptation at target-anchor rates of \(0.01\), \(0.05\), and \(0.10\). In few-shot adaptation, WallPath-PI, WallPath-RF, and the direct tree ensembles are refitted on the source observations together with the target anchors, with residual targets taken relative to the source-fitted multi-wall model, whereas the log-distance and multi-wall models keep their source-fitted coefficients, with or without adding their mean residual at the target anchors. Unlike the frozen ICASSP transfer, few-shot adaptation on the measured data thus refits the learned estimators, and only non-anchor target observations are scored. Results are point-level RMSE, pooled over all held-out observations or macro-averaged over held-out folds. Supplementary Sections~\ref{sec:supp-s1-4} and~\ref{sec:supp-s1-5} give the scenarios, antenna configurations, excluded records, folds, anchor budgets, and model settings.

\subsection{Metrics and statistical analysis}
\label{sec:metrics}

Accuracy is measured by the pixel-wise prediction error \(e_s(\mathbf{u})=\widehat{L}_s(\mathbf{u})-L_s(\mathbf{u})\), the predicted minus the true path loss at receiver pixel \(\mathbf{u}\) of map \(s\). RMSE and the mean absolute error (MAE) are the root mean square and mean absolute value of this error over the valid pixels of a map, and P90 is the 90th percentile of its absolute value (Supplementary Section~\ref{sec:supp-s1-7} gives the formulas). Each metric is computed per map and averaged over the evaluation maps, and tables give the mean and sample standard deviation (SD) over anchor seeds. Regional and non-anchor diagnostics apply the same definitions to the corresponding pixels. Predictions at anchor pixels are scored as produced, without substituting the observed values, and only the IDW and multi-wall residual-IDW baselines reproduce these values, by construction. For each map, the mean squared error equals the squared mean error \(\bar{e}_s^{2}\), a map-level offset, plus the within-map error variance, and averaging the two parts over maps and seeds separates them (Section~\ref{sec:rq2}). Comparisons are paired by evaluation map and anchor mask, and paired differences are summarized over seeds, held-out buildings, and maps. Exploratory uncertainty for these differences uses a building-cluster bootstrap with 20\,000 resamples and the range of the mean when each building is omitted in turn, and for WallPath-PI versus Direct RF an exact two-sided sign test is also reported (Supplementary Section~\ref{sec:supp-s3-4}).
\section{Results}
\label{sec:results}

Unless stated otherwise, results use \(1\%\) anchors and are averaged over anchor seeds 11, 22, and 33. Table~\ref{tab:transfer-main} gives the full-grid and non-anchor RMSE of the tree-based methods and of the analytic and residual-interpolation baselines on all three tasks, and excluding the anchors changes no ranking in it. Section~\ref{sec:task1-results} covers source-like reconstruction. Sections~\ref{sec:rq1}--\ref{sec:rq4} then examine whether predicting the residual transfers better than predicting the path loss, what the refitted prior contributes, which parts of the formulation the gain needs, and how the gain varies with the shift, the buildings, the anchors, and the data.

\begin{table*}[tbp]
\centering
\caption{Mean per-map RMSE (dB) at 1\% anchors on the held-out buildings B21--B25, as mean $\pm$ SD over the three anchor seeds. On Task~2 (unseen frequencies) and Task~3 (unseen frequencies and antennas) the Task~1 estimators are applied frozen. Non-anchor scoring excludes the anchor pixels, and the cross-fitted bias correction applies only to transfer. Bold marks the lowest value in each column of each panel; neural models are compared in Table~\ref{tab:neural-reconstruction}.}
\label{tab:transfer-main}
\footnotesize
\setlength{\tabcolsep}{6pt}
\begin{tabular}{@{}lccc@{}}
\toprule
Method & Task 1 & Task 2 & Task 3 \\
\midrule
\multicolumn{4}{@{}l}{\emph{Full-grid RMSE}} \\
Log-distance prior & 7.468 $\pm$ 0.001 & 10.865 $\pm$ 0.002 & 11.500 $\pm$ 0.001 \\
Multi-wall prior & 5.954 $\pm$ 0.009 & 9.338 $\pm$ 0.007 & 10.152 $\pm$ 0.001 \\
Multi-wall residual IDW & 3.681 $\pm$ 0.022 & 5.627 $\pm$ 0.012 & 5.856 $\pm$ 0.003 \\
\addlinespace[3pt]
Direct RF & 2.890 $\pm$ 0.009 & 4.927 $\pm$ 0.003 & 5.871 $\pm$ 0.019 \\
Direct ExtraTrees & 2.878 $\pm$ 0.015 & 5.519 $\pm$ 0.043 & 7.767 $\pm$ 0.097 \\
\addlinespace[3pt]
Direct RF + cross-fitted bias & -- & 4.797 $\pm$ 0.003 & 5.402 $\pm$ 0.013 \\
Direct ExtraTrees + cross-fitted bias & -- & 4.900 $\pm$ 0.003 & 5.657 $\pm$ 0.020 \\
\addlinespace[3pt]
WallPath-PI & 2.967 $\pm$ 0.008 & 4.819 $\pm$ 0.006 & 5.320 $\pm$ 0.018 \\
WallPath-RF & 2.998 $\pm$ 0.016 & 5.240 $\pm$ 0.036 & 6.300 $\pm$ 0.084 \\
WallPath-Calibrated & 3.019 $\pm$ 0.014 & 5.134 $\pm$ 0.040 & 6.276 $\pm$ 0.079 \\
\addlinespace[3pt]
Log-distance direct ExtraTrees & \textbf{2.643 $\pm$ 0.006} & 6.016 $\pm$ 0.157 & 10.076 $\pm$ 0.312 \\
Log-distance residual ExtraTrees & 2.665 $\pm$ 0.010 & \textbf{4.292 $\pm$ 0.002} & \textbf{4.501 $\pm$ 0.005} \\
Log-distance residual ExtraTrees, no wall inputs & 2.794 $\pm$ 0.009 & 4.424 $\pm$ 0.003 & 4.563 $\pm$ 0.006 \\
\midrule
\multicolumn{4}{@{}l}{\emph{Non-anchor RMSE}} \\
Log-distance prior & 7.469 $\pm$ 0.001 & 10.866 $\pm$ 0.002 & 11.501 $\pm$ 0.001 \\
Multi-wall prior & 5.956 $\pm$ 0.009 & 9.341 $\pm$ 0.007 & 10.154 $\pm$ 0.001 \\
Multi-wall residual IDW & 3.700 $\pm$ 0.022 & 5.656 $\pm$ 0.012 & 5.886 $\pm$ 0.003 \\
\addlinespace[3pt]
Direct RF & 2.903 $\pm$ 0.009 & 4.946 $\pm$ 0.003 & 5.890 $\pm$ 0.019 \\
Direct ExtraTrees & 2.891 $\pm$ 0.015 & 5.536 $\pm$ 0.042 & 7.780 $\pm$ 0.097 \\
\addlinespace[3pt]
Direct RF + cross-fitted bias & -- & 4.816 $\pm$ 0.003 & 5.421 $\pm$ 0.013 \\
Direct ExtraTrees + cross-fitted bias & -- & 4.918 $\pm$ 0.003 & 5.674 $\pm$ 0.020 \\
\addlinespace[3pt]
WallPath-PI & 2.981 $\pm$ 0.008 & 4.839 $\pm$ 0.006 & 5.340 $\pm$ 0.019 \\
WallPath-RF & 3.012 $\pm$ 0.016 & 5.259 $\pm$ 0.036 & 6.318 $\pm$ 0.083 \\
WallPath-Calibrated & 3.032 $\pm$ 0.014 & 5.155 $\pm$ 0.040 & 6.298 $\pm$ 0.079 \\
\addlinespace[3pt]
Log-distance direct ExtraTrees & \textbf{2.654 $\pm$ 0.006} & 6.031 $\pm$ 0.156 & 10.086 $\pm$ 0.312 \\
Log-distance residual ExtraTrees & 2.678 $\pm$ 0.010 & \textbf{4.313 $\pm$ 0.002} & \textbf{4.523 $\pm$ 0.005} \\
Log-distance residual ExtraTrees, no wall inputs & 2.807 $\pm$ 0.009 & 4.446 $\pm$ 0.003 & 4.585 $\pm$ 0.006 \\
\bottomrule
\end{tabular}
\end{table*}

\subsection{Source-like reconstruction}
\label{sec:task1-results}

Without a change of frequency or antenna, the learned ensembles are far more accurate than the classical baselines. Each direct tree ensemble is slightly more accurate in RMSE than its residual counterpart, whereas WallPath-PI gives the lowest MAE and P90 error at the two highest anchor rates. At \(\rho=0.01\), all ensembles reach \(2.643\) to \(3.019\)~dB on the held-out Task~1 buildings (Table~\ref{tab:transfer-main}), against \(3.681\)~dB for the most accurate classical method, multi-wall residual IDW. Direct ExtraTrees reaches \(2.878\)~dB, Direct RF \(2.890\)~dB, and WallPath-PI \(2.967\)~dB, and with the log-distance inputs the direct and residual ExtraTrees reach \(2.643\) and \(2.665\)~dB. Table~\ref{tab:task1-rmse} extends the comparison of WallPath-PI, Direct RF, Direct ExtraTrees, and the classical baselines to anchor rates from \(0.5\%\) to \(10\%\). At every rate, the three ensembles beat every analytic and interpolation baseline, and all methods improve as the anchor rate rises. Direct ExtraTrees keeps the lowest RMSE at all four rates under both full-grid and non-anchor scoring, although its lead over WallPath-PI shrinks to \(1.938\) against \(1.951\)~dB at \(\rho=0.10\). Among the classical methods, multi-wall residual IDW improves on multi-wall fitting and on IDW alone at every rate. In MAE and P90 error, WallPath-PI is the most accurate of the three ensembles at \(\rho=0.05\) and \(0.10\), on the full grid and on the non-anchor pixels alike (Supplementary Table~\ref{tab:task1-mae-p90}). Without a frequency or antenna shift, neither prediction target is better outright.

\begin{table*}[tbp]
\centering
\caption{Task~1 mean per-map RMSE (dB) on B21--B25 by anchor rate $\rho$, under full-grid and non-anchor scoring, as mean $\pm$ SD over the three anchor seeds. Bold marks the lowest value among these methods at each rate in each panel.}
\label{tab:task1-rmse}
\footnotesize
\setlength{\tabcolsep}{8pt}
\begin{tabular}{lcccc}
\toprule
Method & 0.005 & 0.010 & 0.050 & 0.100 \\
\midrule
\multicolumn{5}{l}{\textit{Full-grid RMSE}} \\
WallPath-PI & 3.328 $\pm$ 0.015 & 2.967 $\pm$ 0.008 & 2.249 $\pm$ 0.007 & 1.951 $\pm$ 0.003 \\
Direct RF & 3.222 $\pm$ 0.013 & 2.890 $\pm$ 0.009 & 2.228 $\pm$ 0.008 & 1.949 $\pm$ 0.001 \\
Direct ExtraTrees & \textbf{3.205 $\pm$ 0.017} & \textbf{2.878 $\pm$ 0.015} & \textbf{2.214 $\pm$ 0.006} & \textbf{1.938 $\pm$ 0.002} \\
Multi-wall residual IDW & 4.094 $\pm$ 0.031 & 3.681 $\pm$ 0.022 & 2.987 $\pm$ 0.011 & 2.748 $\pm$ 0.005 \\
IDW & 4.774 $\pm$ 0.006 & 4.244 $\pm$ 0.015 & 3.371 $\pm$ 0.005 & 3.079 $\pm$ 0.003 \\
Multi-wall & 6.059 $\pm$ 0.010 & 5.954 $\pm$ 0.009 & 5.870 $\pm$ 0.001 & 5.861 $\pm$ 0.000 \\
Log-distance & 7.502 $\pm$ 0.003 & 7.468 $\pm$ 0.001 & 7.444 $\pm$ 0.000 & 7.442 $\pm$ 0.000 \\
\midrule
\multicolumn{5}{l}{\textit{Non-anchor RMSE}} \\
WallPath-PI & 3.336 $\pm$ 0.015 & 2.981 $\pm$ 0.008 & 2.305 $\pm$ 0.007 & 2.054 $\pm$ 0.003 \\
Direct RF & 3.229 $\pm$ 0.013 & 2.903 $\pm$ 0.009 & 2.280 $\pm$ 0.008 & 2.048 $\pm$ 0.001 \\
Direct ExtraTrees & \textbf{3.212 $\pm$ 0.017} & \textbf{2.891 $\pm$ 0.015} & \textbf{2.265 $\pm$ 0.006} & \textbf{2.034 $\pm$ 0.002} \\
Multi-wall residual IDW & 4.104 $\pm$ 0.031 & 3.700 $\pm$ 0.022 & 3.065 $\pm$ 0.012 & 2.897 $\pm$ 0.005 \\
IDW & 4.786 $\pm$ 0.006 & 4.265 $\pm$ 0.015 & 3.458 $\pm$ 0.006 & 3.246 $\pm$ 0.004 \\
Multi-wall & 6.060 $\pm$ 0.011 & 5.956 $\pm$ 0.009 & 5.871 $\pm$ 0.001 & 5.863 $\pm$ 0.001 \\
Log-distance & 7.502 $\pm$ 0.003 & 7.469 $\pm$ 0.001 & 7.445 $\pm$ 0.000 & 7.442 $\pm$ 0.000 \\
\bottomrule
\end{tabular}
\end{table*}

\subsection{Residual versus direct prediction under frozen transfer}
\label{sec:rq1}

\begin{figure*}[tbp]
    \centering
    \includegraphics[width=0.82\textwidth]{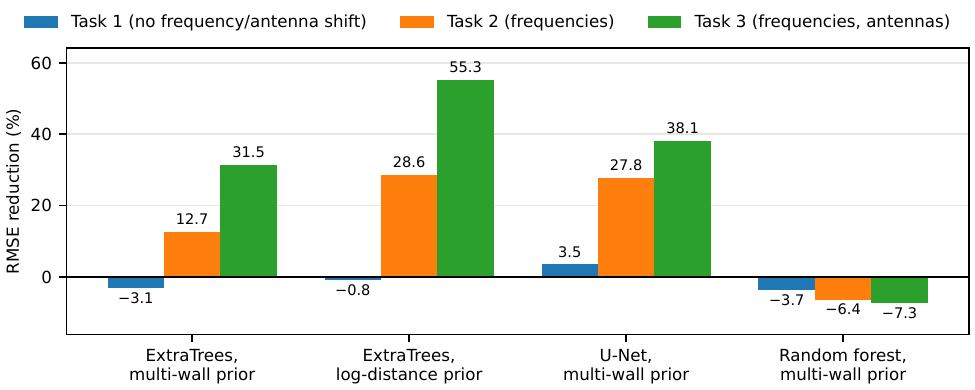}
    \caption{Reduction in RMSE from predicting the residual instead of the path loss with identical inputs, at \(1\%\) anchors (values of Table~\ref{tab:residual-effect}). Negative bars mean that the residual target raises the error.}
    \label{fig:residual-effect}
\end{figure*}

With identical inputs, predicting the residual of the refitted prior transfers markedly better than predicting the path loss, with both priors and for both ExtraTrees and a U-Net, but not for a random forest. Table~\ref{tab:residual-effect} isolates the prediction target, and Figure~\ref{fig:residual-effect} plots the resulting change in RMSE. With the multi-wall inputs, WallPath-PI lowers the RMSE of Direct ExtraTrees from \(5.519\) to \(4.819\)~dB on Task~2 (\(12.7\%\)) and from \(7.767\) to \(5.320\)~dB on Task~3 (\(31.5\%\)). With the log-distance inputs and a shared random seed, the residual learner lowers RMSE from \(6.016\) to \(4.292\)~dB (\(28.6\%\)) and from \(10.076\) to \(4.501\)~dB (\(55.3\%\)), and the residual U-Net lowers the RMSE of the direct U-Net from \(5.156\) to \(3.725\)~dB (\(27.8\%\)) and from \(6.590\) to \(4.077\)~dB (\(38.1\%\)). For both ExtraTrees pairs, the transfer gain holds for every anchor seed and in every held-out building (Section~\ref{sec:rq4}). On Task~1, by contrast, the residual target raises the RMSE of ExtraTrees by \(3.1\%\) and \(0.8\%\) with the two priors, while it lowers that of the U-Net by \(3.5\%\). For the random forest, it raises RMSE on all three tasks, by \(3.7\%\), \(6.4\%\), and \(7.3\%\).

\begin{table*}[tbp]
\centering
\caption{Effect of the prediction target with identical inputs: mean per-map RMSE (dB) at 1\% anchors, averaged over the three anchor seeds, of learners that predict the path loss (Direct) or the residual of the refitted prior (Residual). Change is (residual $-$ direct)/direct, so negative values favor the residual target. Inputs is the number of input features, which the U-Nets take as maps. U-Net values come from a separate implementation (Table~\ref{tab:neural-reconstruction}).}
\label{tab:residual-effect}
\footnotesize
\setlength{\tabcolsep}{4pt}
\begin{tabular}{@{}>{\raggedright\arraybackslash}p{2.8cm}cccccccccc@{}}
\toprule
& & \multicolumn{3}{c}{Task 1} & \multicolumn{3}{c}{Task 2} & \multicolumn{3}{c}{Task 3} \\
& & \multicolumn{3}{c}{(no frequency/antenna shift)} & \multicolumn{3}{c}{(frequencies)} & \multicolumn{3}{c}{(frequencies, antennas)} \\
\cmidrule(lr){3-5}\cmidrule(lr){6-8}\cmidrule(l){9-11}
Learner and prior & Inputs & Direct & Residual & Change & Direct & Residual & Change & Direct & Residual & Change \\
\midrule
ExtraTrees,\newline multi-wall & 27 & 2.878 & 2.967 & 3.1\% & 5.519 & 4.819 & $-$12.7\% & 7.767 & 5.320 & $-$31.5\% \\
\addlinespace[3pt]
ExtraTrees,\newline log-distance & 25 & 2.643 & 2.665 & 0.8\% & 6.016 & 4.292 & $-$28.6\% & 10.076 & 4.501 & $-$55.3\% \\
\addlinespace[3pt]
Random forest,\newline multi-wall & 27 & 2.890 & 2.998 & 3.7\% & 4.927 & 5.240 & 6.4\% & 5.871 & 6.300 & 7.3\% \\
\addlinespace[3pt]
U-Net,\newline multi-wall & maps & 2.162 & 2.085 & $-$3.5\% & 5.156 & 3.725 & $-$27.8\% & 6.590 & 4.077 & $-$38.1\% \\
\bottomrule
\end{tabular}
\end{table*}

Among all methods, the residual U-Net has the lowest full-grid and non-anchor RMSE on every task, with \(2.085\), \(3.725\), and \(4.077\)~dB (Table~\ref{tab:neural-reconstruction}). The reconstruction baseline RadioUNet-S reaches \(4.293\) and \(4.607\)~dB on the transfer tasks, close to the log-distance residual ExtraTrees (\(4.292\) and \(4.501\)~dB) and below WallPath-PI (\(4.819\) and \(5.320\)~dB). The neural and tree results come from separate implementations, so these comparisons across learner families are descriptive, and the paired comparisons are those within each family in Table~\ref{tab:residual-effect}.

\begin{table*}[tbp]
\centering
\caption{Mean per-map RMSE (dB) of the neural models and WallPath-PI at 1\% anchors, under full-grid and non-anchor scoring, as mean $\pm$ SD over the three anchor seeds. The neural results come from a separate implementation and are not strictly paired with those of WallPath-PI. Bold marks the lowest value in each column of each panel.}
\label{tab:neural-reconstruction}
\footnotesize
\setlength{\tabcolsep}{8pt}
\begin{tabular}{@{}lccc@{}}
\toprule
Method & Task 1 & Task 2 & Task 3 \\
\midrule
\multicolumn{4}{@{}l}{\emph{Full-grid RMSE}} \\
WallPath-PI & 2.967 $\pm$ 0.008 & 4.819 $\pm$ 0.006 & 5.320 $\pm$ 0.018 \\
Direct U-Net & 2.162 $\pm$ 0.037 & 5.156 $\pm$ 0.053 & 6.590 $\pm$ 0.147 \\
Direct U-Net + anchor bias & 2.156 $\pm$ 0.030 & 4.401 $\pm$ 0.071 & 4.969 $\pm$ 0.125 \\
Residual U-Net & \textbf{2.085 $\pm$ 0.014} & \textbf{3.725 $\pm$ 0.098} & \textbf{4.077 $\pm$ 0.134} \\
RadioUNet-S & 2.584 $\pm$ 0.041 & 4.293 $\pm$ 0.050 & 4.607 $\pm$ 0.061 \\
\midrule
\multicolumn{4}{@{}l}{\emph{Non-anchor RMSE}} \\
WallPath-PI & 2.981 $\pm$ 0.008 & 4.839 $\pm$ 0.006 & 5.340 $\pm$ 0.019 \\
Direct U-Net & 2.168 $\pm$ 0.037 & 5.166 $\pm$ 0.053 & 6.600 $\pm$ 0.147 \\
Direct U-Net + anchor bias & 2.163 $\pm$ 0.030 & 4.411 $\pm$ 0.071 & 4.980 $\pm$ 0.125 \\
Residual U-Net & \textbf{2.072 $\pm$ 0.012} & \textbf{3.725 $\pm$ 0.097} & \textbf{4.080 $\pm$ 0.132} \\
RadioUNet-S & 2.595 $\pm$ 0.041 & 4.309 $\pm$ 0.050 & 4.623 $\pm$ 0.060 \\
\bottomrule
\end{tabular}
\end{table*}

\subsection{What the refitted prior contributes}
\label{sec:rq2}

Frozen direct ExtraTrees underpredict the path loss of the shifted maps by a map-level offset that the refitted prior removes, and this offset accounts for most of the residual advantage. Table~\ref{tab:offset-decomposition} splits the mean squared error of each method into a map-level offset and the within-map error variance (Section~\ref{sec:metrics}). On average, the direct ExtraTrees learners underpredict path loss by \(2.07\) and \(4.92\)~dB on Tasks~2 and~3 with the multi-wall inputs and by \(3.24\) and \(7.76\)~dB with the log-distance inputs, while the free-space loss alone rises by \(6.3\)~dB at f2 and \(12.1\)~dB at f3 (Section~\ref{sec:frozen-inference}). These offsets make up \(31.5\%\) and \(55.7\%\) of the mean squared error with the multi-wall inputs and \(53.0\%\) and \(73.1\%\) with the log-distance inputs. Predicting the residual nearly removes them. The mean squared offset falls from \(13.94\) to \(1.13\)~dB\(^2\) on Task~2 and from \(47.39\) to \(3.52\)~dB\(^2\) on Task~3 with the multi-wall prior, and from \(31.72\) to \(0.24\) and from \(108.14\) to \(0.35\)~dB\(^2\) with the log-distance prior, whose residual learner keeps its mean error within \(0.3\)~dB of zero. The residual target also lowers the within-map variance (Table~\ref{tab:offset-decomposition}). Of the total reduction in mean squared error, the smaller offset accounts for \(81\)--\(87\%\) in both ExtraTrees pairs and the smaller within-map error for the rest.

\begin{table*}[tbp]
\centering
\caption{Map-level offset and within-map error under frozen transfer at 1\% anchors, averaged over maps and the three anchor seeds. Offset is the squared mean error of a map and Within-map its error variance, which add up to its mean squared error. Mean error is prediction minus truth, so negative values mean underprediction. Share is the offset as a percentage of the mean squared error.}
\label{tab:offset-decomposition}
\footnotesize
\setlength{\tabcolsep}{4pt}
\begin{tabular}{@{}lcccc@{}}
\toprule
Method & Mean error (dB) & Offset (dB$^2$) & Within-map (dB$^2$) & Share (\%) \\
\midrule
\multicolumn{5}{@{}l}{\emph{Task 2 (frequencies)}} \\
Direct ExtraTrees & $-$2.07 & 13.94 & 30.30 & 31.5 \\
WallPath-PI & $-$0.38 & 1.13 & 27.20 & 4.0 \\
\addlinespace[3pt]
Log-distance direct ExtraTrees & $-$3.24 & 31.72 & 28.12 & 53.0 \\
Log-distance residual ExtraTrees & $-$0.11 & 0.24 & 21.72 & 1.1 \\
\addlinespace[3pt]
Direct RF & $-$0.82 & 2.48 & 28.08 & 8.1 \\
WallPath-RF & $-$0.53 & 2.60 & 34.29 & 7.0 \\
\midrule
\multicolumn{5}{@{}l}{\emph{Task 3 (frequencies, antennas)}} \\
Direct ExtraTrees & $-$4.92 & 47.39 & 37.74 & 55.7 \\
WallPath-PI & $-$0.99 & 3.52 & 30.85 & 10.2 \\
\addlinespace[3pt]
Log-distance direct ExtraTrees & $-$7.76 & 108.14 & 39.70 & 73.1 \\
Log-distance residual ExtraTrees & $-$0.30 & 0.35 & 22.96 & 1.5 \\
\addlinespace[3pt]
Direct RF & $-$2.00 & 8.48 & 34.41 & 19.8 \\
WallPath-RF & $-$1.43 & 8.86 & 47.50 & 15.7 \\
\bottomrule
\end{tabular}
\end{table*}

Correcting the offset without changing the target recovers part of this gain. A cross-fitted anchor bias brings Direct ExtraTrees from \(5.519\) to \(4.900\)~dB on Task~2 and from \(7.767\) to \(5.657\)~dB on Task~3, most of the way to WallPath-PI (\(4.819\) and \(5.320\)~dB), and Direct RF from \(4.927\) to \(4.797\) and from \(5.871\) to \(5.402\)~dB (Table~\ref{tab:transfer-main}). The residual ExtraTrees learners and the residual U-Net still stay ahead of the bias-corrected direct learners of their own family. Relative to bias-corrected Direct ExtraTrees, WallPath-PI is \(1.7\%\) and \(6.0\%\) more accurate and the log-distance residual ExtraTrees \(12.4\%\) and \(20.4\%\), and the residual U-Net is \(15.4\%\) and \(17.9\%\) more accurate than the bias-corrected direct U-Net. The bias-corrected Direct ExtraTrees uses the 27 multi-wall inputs, and no bias correction was run for the direct learner on the 25 log-distance inputs. Among the bias-corrected tree ensembles, only Direct RF is more accurate than WallPath-PI, and only on Task~2 (\(4.797\) against \(4.819\)~dB, but \(5.402\) against \(5.320\)~dB on Task~3).

The random forest shows where the mechanism does not apply. Its direct transfer error carries smaller offsets, \(8.1\%\) and \(19.8\%\) of the mean squared error, and the residual target leaves them nearly unchanged (\(2.48\) against \(2.60\) and \(8.48\) against \(8.86\)~dB\(^2\)) while raising the within-map variance from \(28.08\) to \(34.29\) and from \(34.41\) to \(47.50\)~dB\(^2\). Among the tree ensembles in Table~\ref{tab:offset-decomposition}, the residual target thus helps where the transfer error of the direct learner carries a large map-level offset. Why the random-forest residual learner varies more within maps is not isolated by these experiments.

\subsection{Components of the gain}
\label{sec:rq3}

The gain depends on the residual context. The multi-wall form of the prior is not required, and explicit wall and interface inputs add a small but consistent improvement. Table~\ref{tab:factorial-ablation} crosses two prediction bases, the multi-wall prior of WallPath-PI and the multi-wall prior plus residual IDW, with the inclusion or omission of the six inputs of the residual context (Section~\ref{sec:sparse-residual-representation}). The reduced-context configurations still fit their prediction bases to the anchors and keep all other inputs, including the nearest-anchor distances and the anchor density, so they are not anchor-free, and residual IDW stays in place where it serves as the prediction base. WallPath-Calibrated, which changes its base and its access to residual-valued inputs at the same time, corresponds to neither cell exactly (Section~\ref{sec:implementations}).

\begin{table*}[tbp]
\centering
\caption{$2\times2$ ablation of the prediction base and the residual context at 1\% anchors: mean per-map full-grid RMSE (dB), as mean $\pm$ SD over the three anchor seeds. MW is the multi-wall prior and RIDW the residual IDW added to it. Features is the number of input features. Bold marks the lowest value in each task.}
\label{tab:factorial-ablation}
\footnotesize
\setlength{\tabcolsep}{7pt}
\begin{tabular}{cllcccc}
\toprule
Cell & Prediction base & Residual context & Features & Task 1 & Task 2 & Task 3 \\
\midrule
A & MW & Present & 27 & 2.967 $\pm$ 0.008 & 4.819 $\pm$ 0.006 & \textbf{5.320 $\pm$ 0.018} \\
B & MW & Omitted & 21 & 4.879 $\pm$ 0.014 & 8.307 $\pm$ 0.023 & 10.885 $\pm$ 0.059 \\
C & MW+RIDW & Present & 27 & \textbf{2.911 $\pm$ 0.005} & \textbf{4.782 $\pm$ 0.025} & 5.329 $\pm$ 0.073 \\
D & MW+RIDW & Omitted & 21 & 3.144 $\pm$ 0.012 & 5.298 $\pm$ 0.057 & 6.354 $\pm$ 0.191 \\
\bottomrule
\end{tabular}
\end{table*}

\begin{table*}[t]
\centering
\caption{Paired contrasts of the retrospective controls (Section~\ref{sec:model-selection-history}) at 1\% anchors. Diff. is the comparator's minus the candidate's per-map RMSE (dB), so positive values favor the candidate, named first, and Rel. is this difference relative to the comparator's mean RMSE. Seeds, Buildings, and Maps give the anchor seeds, held-out buildings, and share of maps with a positive difference. The 95\% interval and the omit-one range are those of Section~\ref{sec:metrics}. The last column gives the difference under non-anchor scoring.}
\label{tab:contrasts}
\footnotesize
\setlength{\tabcolsep}{5pt}
\begin{tabular}{@{}ccccccccc@{}}
\toprule
Task & \shortstack{Diff.\\(dB)} & \shortstack{Rel.\\(\%)} & Seeds & Buildings & \shortstack{Maps\\(\%)} & 95\% interval & Omit-one range & \shortstack{Non-anchor\\diff. (dB)} \\
\midrule
\multicolumn{9}{@{}l}{\emph{C1 Log-distance residual ExtraTrees vs log-distance direct ExtraTrees}} \\
1 & $-$0.022 & $-$0.8 & 0/3 & 1/5 & 28.0 & [$-$0.067, 0.036] & [$-$0.050, $-$0.006] & $-$0.024 \\
2 & 1.723 & 28.6 & 3/3 & 5/5 & 74.9 & [0.959, 2.813] & [1.194, 1.972] & 1.718 \\
3 & 5.574 & 55.3 & 3/3 & 5/5 & 96.6 & [4.439, 7.262] & [4.739, 5.949] & 5.564 \\
\addlinespace[3pt]
\multicolumn{9}{@{}l}{\emph{C2 Log-distance direct ExtraTrees vs Direct ExtraTrees}} \\
1 & 0.236 & 8.2 & 3/3 & 5/5 & 80.4 & [0.076, 0.417] & [0.152, 0.283] & 0.236 \\
2 & $-$0.497 & $-$9.0 & 0/3 & 1/5 & 45.5 & [$-$0.875, $-$0.079] & [$-$0.675, $-$0.346] & $-$0.495 \\
3 & $-$2.309 & $-$29.7 & 0/3 & 0/5 & 10.0 & [$-$2.818, $-$1.811] & [$-$2.508, $-$2.088] & $-$2.306 \\
\addlinespace[3pt]
\multicolumn{9}{@{}l}{\emph{C3 Log-distance residual ExtraTrees with vs without wall inputs}} \\
1 & 0.128 & 4.6 & 3/3 & 5/5 & 94.4 & [0.090, 0.177] & [0.105, 0.142] & 0.129 \\
2 & 0.132 & 3.0 & 3/3 & 5/5 & 93.3 & [0.091, 0.180] & [0.113, 0.147] & 0.133 \\
3 & 0.062 & 1.4 & 3/3 & 5/5 & 71.3 & [0.022, 0.107] & [0.041, 0.076] & 0.063 \\
\addlinespace[3pt]
\multicolumn{9}{@{}l}{\emph{C4 Log-distance residual ExtraTrees without wall inputs vs WallPath-PI}} \\
1 & 0.174 & 5.8 & 3/3 & 4/5 & 74.0 & [0.060, 0.278] & [0.130, 0.222] & 0.174 \\
2 & 0.394 & 8.2 & 3/3 & 5/5 & 78.3 & [0.230, 0.558] & [0.335, 0.440] & 0.394 \\
3 & 0.756 & 14.2 & 3/3 & 5/5 & 88.7 & [0.524, 0.988] & [0.669, 0.840] & 0.755 \\
\addlinespace[3pt]
\multicolumn{9}{@{}l}{\emph{C5 Log-distance residual ExtraTrees without wall inputs vs Direct ExtraTrees}} \\
1 & 0.085 & 2.9 & 3/3 & 4/5 & 48.8 & [$-$0.039, 0.264] & [$-$0.002, 0.128] & 0.083 \\
2 & 1.095 & 19.8 & 3/3 & 5/5 & 76.7 & [0.509, 1.862] & [0.735, 1.288] & 1.090 \\
3 & 3.203 & 41.2 & 3/3 & 5/5 & 96.5 & [2.294, 4.446] & [2.610, 3.506] & 3.195 \\
\addlinespace[3pt]
\multicolumn{9}{@{}l}{\emph{C6 Log-distance residual ExtraTrees without wall inputs vs Direct RF}} \\
1 & 0.096 & 3.3 & 3/3 & 4/5 & 54.0 & [$-$0.019, 0.247] & [0.023, 0.139] & 0.095 \\
2 & 0.503 & 10.2 & 3/3 & 5/5 & 73.2 & [0.288, 0.704] & [0.430, 0.589] & 0.500 \\
3 & 1.308 & 22.3 & 3/3 & 5/5 & 95.4 & [0.951, 1.665] & [1.185, 1.459] & 1.304 \\
\bottomrule
\end{tabular}
\end{table*}

With the full residual context, the choice of base matters little. Adding residual IDW to the base lowers RMSE from \(2.967\) to \(2.911\)~dB on Task~1 and from \(4.819\) to \(4.782\)~dB on Task~2, whereas on Task~3 the multi-wall base is narrowly better (\(5.320\) against \(5.329\)~dB), with a building-cluster interval that includes zero (Supplementary Section~\ref{sec:supp-factorial-statistics}). Omitting the residual context worsens every task under both bases. The loss is largest on Task~3, where the reduced-context learners become less accurate than their own prediction bases, with \(10.885\)~dB for cell~B against \(10.152\)~dB for the multi-wall prior alone and \(6.354\)~dB for cell~D against \(5.856\)~dB for multi-wall residual IDW (Table~\ref{tab:transfer-main}). On Task~2, both reduced-context cells still improve on their bases (\(8.307\) against \(9.338\)~dB and \(5.298\) against \(5.627\)~dB). The residual context thus matters as a group, although the ablation identifies neither a uniquely necessary input nor, with the full inputs, a base that is best on every task.

With the log-distance prior and its 25 inputs, the residual ExtraTrees learner is more accurate than WallPath-PI on every task, at \(2.665\), \(4.292\), and \(4.501\)~dB against \(2.967\), \(4.819\), and \(5.320\)~dB (Table~\ref{tab:transfer-main}). Removing the eight explicit wall and interface inputs from this learner raises its RMSE by \(0.128\), \(0.132\), and \(0.062\)~dB on Tasks~1--3, so these inputs lower the RMSE by \(4.6\%\), \(3.0\%\), and \(1.4\%\) relative to the learner without them (Table~\ref{tab:contrasts}, C3). The improvement holds for every seed and building, and its intervals exclude zero. Even without the explicit wall inputs, the log-distance residual learner remains more accurate than WallPath-PI on all three tasks, by \(5.8\%\), \(8.2\%\), and \(14.2\%\) (C4), and under transfer it beats Direct ExtraTrees by \(19.8\%\) and \(41.2\%\) and Direct RF by \(10.2\%\) and \(22.3\%\) (C5 and C6). On Task~1, its advantage over the direct ensembles is small, \(2.9\%\) and \(3.3\%\), with intervals that include zero. Because its anchor residuals can still reflect obstruction, this control removes the explicit wall information but not every effect of the walls. Contrast C2 confirms that the inputs alone do not explain the transfer gain. Log-distance direct ExtraTrees, with 25 inputs, is \(8.2\%\) more accurate than Direct ExtraTrees, with 27, on Task~1 but \(9.0\%\) and \(29.7\%\) less accurate on Tasks~2 and~3. For MAE and P90 error, every contrast has the same sign as for RMSE (Supplementary Section~\ref{sec:supp-retrospective-controls}).

\subsection{Variation with the shift, buildings, anchors, and data}
\label{sec:rq4}

The gain grows with the extent of the shift and holds in every held-out building for the matched ExtraTrees pairs. Denser anchors help the frozen learner and noisier anchors hurt it. On measured data, where all models are refitted, the most accurate method changes with the evaluation protocol.

\begin{figure*}[t]
    \centering
    \includegraphics[width=\textwidth]{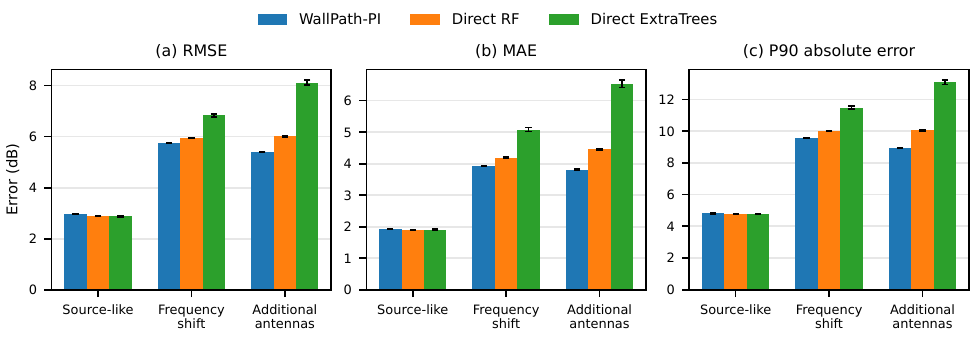}
    \caption{Frozen-transfer error by condition at \(1\%\) anchors: (a) RMSE, (b) MAE, and (c) P90 absolute error. Bars are mean per-map errors over the three anchor seeds, and error bars show one SD. The source-like (Ant1-f1) and frequency-shift (Ant1-f2/f3) maps are common to Tasks~2 and~3, and the additional antennas (Ant2--Ant5) occur only in Task~3.}
    \label{fig:transfer-condition-breakdown}
\end{figure*}

\begin{figure*}[t]
    \centering
    \includegraphics[width=\textwidth]{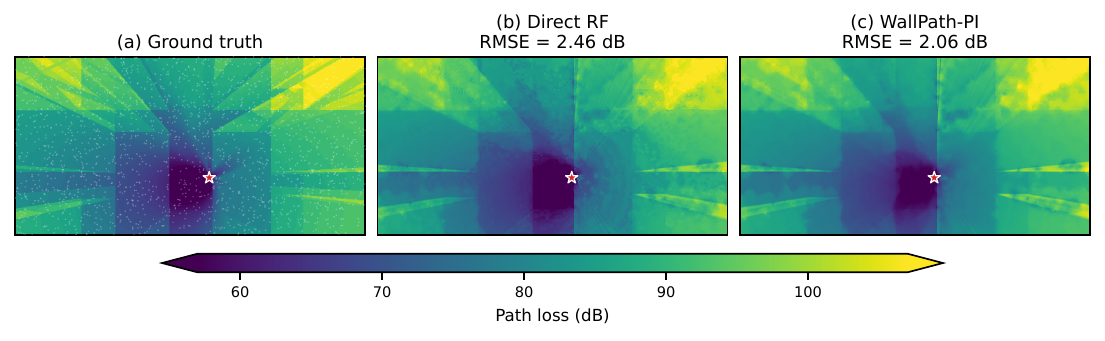}

    \vspace{0.4em}

    \includegraphics[width=0.72\textwidth]{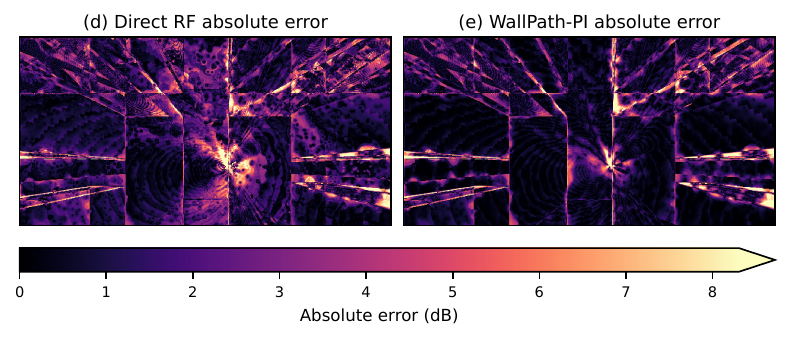}
    \caption{Frozen-transfer example at \(1\%\) anchors for map \texttt{B23\_Ant5\_f1\_S3}, the additional-antenna case with the lower-median paired RMSE difference for anchor seed~11. Panels (a)--(c) show the target and the Direct RF and WallPath-PI predictions, and panels (d) and (e) the absolute errors. White points are the anchors and the red star is the transmitter. The color scales span the 2nd--98th percentiles of the target and zero to the pooled 99th percentile of the errors.}
    \label{fig:task3-qualitative-additional-antenna}
\end{figure*}

\paragraph{Extent of the shift}
Within the transfer tasks, the advantage of WallPath-PI over the two direct ensembles in Figure~\ref{fig:transfer-condition-breakdown} is confined to the conditions absent from Task~1. Of these three ensembles, Direct ExtraTrees has the lowest RMSE and Direct RF the lowest MAE and P90 error on the source-like Ant1-f1 maps, and the RMSE, MAE, and P90 error of WallPath-PI exceed those of Direct RF by \(2.67\%\), \(1.24\%\), and \(0.68\%\). The frequency changes reverse this ordering, and the antenna changes widen the gap. Relative to Direct RF, WallPath-PI reduces the three errors by \(3.38\%\), \(6.49\%\), and \(4.56\%\) for Ant1-f2/f3 and by \(10.32\%\), \(14.42\%\), and \(11.04\%\) for Ant2--Ant5, while Direct ExtraTrees degrades most. Figure~\ref{fig:task3-qualitative-additional-antenna} shows an additional-antenna case, the map with the lower-median paired RMSE difference for anchor seed~11. There WallPath-PI reduces RMSE from \(2.46\) to \(2.06\)~dB and suppresses several broad error regions, although localized interface errors remain. Figures~\ref{fig:supp-source-like-qualitative} and~\ref{fig:supp-frequency-shift-qualitative} in Supplementary Section~\ref{sec:supp-qualitative-transfer} show the corresponding source-like and frequency-shift cases.

\paragraph{Held-out buildings}
Table~\ref{tab:building-level} gives building-level paired differences for the two matched ExtraTrees pairs and for WallPath-PI against Direct RF, the most accurate uncorrected direct ensemble under transfer. In both ExtraTrees pairs, every building and every anchor seed favors the residual target on both transfer tasks (Tables~\ref{tab:transfer-main} and~\ref{tab:contrasts}). The residual learners win \(60.7\%\) and \(93.0\%\) of the Task~2 and Task~3 maps in the multi-wall pair and \(74.9\%\) and \(96.6\%\) in the log-distance pair. All four building-cluster intervals exclude zero, and the mean advantage stays positive whichever building is excluded (Table~\ref{tab:building-level}). Non-anchor scoring changes the mean differences of both pairs by at most \(0.011\)~dB. On Task~1, the log-distance comparison instead favors the direct learner for all three seeds, by \(0.022\)~dB, with an interval of \([-0.067,\,0.036]\)~dB that includes zero (Table~\ref{tab:contrasts}, C1).

The comparison with Direct RF is closer. On Task~2, WallPath-PI wins 374 of 750 maps (\(49.9\%\)) yet has a mean advantage of \(0.108\)~dB and the lower task-level mean for all three seeds (Supplementary Section~\ref{sec:supp-s3-2}). Its interval of \([0.001,\,0.225]\)~dB becomes \([-0.001,\,0.223]\)~dB under non-anchor scoring and so includes zero (Supplementary Section~\ref{sec:supp-s3-4}). On Task~3, WallPath-PI wins 4844 of 5550 maps (\(87.3\%\)) and all five buildings, with an interval of \([0.356,\,0.758]\)~dB. Excluding any one building leaves a positive mean difference on both tasks, although B22 favors Direct RF on Task~2. Because these analyses reuse the same five buildings without retraining, their intervals are exploratory. Across regions, WallPath-PI improves on Direct RF in most Task~3 diagnostics, although its wall-region advantage is small (\(0.67\%\), with an interval that crosses zero), and on Task~2 it is less accurate in line-of-sight and wall/interface pixels (Supplementary Section~\ref{sec:supp-s3-5}).

\begin{table*}[tbp]
\centering
\caption{Building-level paired RMSE differences (dB) under frozen transfer at 1\% anchors, averaged over the maps of a building and the three anchor seeds. Each entry is the comparator's minus the candidate's RMSE, so positive values favor the first-named method. The omit-one range, the 95\% interval, and Maps are defined as in Table~\ref{tab:contrasts}.}
\label{tab:building-level}
\footnotesize
\setlength{\tabcolsep}{6pt}
\begin{tabular}{lcccccc}
\toprule
& \multicolumn{2}{c}{WallPath-PI vs Direct ExtraTrees} & \multicolumn{2}{c}{Log-distance residual vs direct} & \multicolumn{2}{c}{WallPath-PI vs Direct RF} \\
\cmidrule(lr){2-3}\cmidrule(lr){4-5}\cmidrule(lr){6-7}
Building & Task 2 & Task 3 & Task 2 & Task 3 & Task 2 & Task 3 \\
\midrule
B21 & 1.908 & 4.473 & 3.840 & 8.917 & 0.168 & 0.693 \\
B22 & 0.098 & 1.571 & 0.728 & 4.074 & $-$0.068 & 0.281 \\
B23 & 0.627 & 2.178 & 1.818 & 5.485 & 0.318 & 0.923 \\
B24 & 0.284 & 1.820 & 1.127 & 4.650 & 0.085 & 0.510 \\
B25 & 0.586 & 2.194 & 1.105 & 4.745 & 0.039 & 0.353 \\
\midrule
All maps & 0.701 & 2.447 & 1.723 & 5.574 & 0.108 & 0.552 \\
Omit-one range & [0.399, 0.851] & [1.941, 2.666] & [1.194, 1.972] & [4.739, 5.949] & [0.056, 0.153] & [0.459, 0.620] \\
95\% interval & [0.270, 1.319] & [1.770, 3.487] & [0.959, 2.813] & [4.439, 7.262] & [0.001, 0.225] & [0.356, 0.758] \\
Maps (\%) & 60.7 & 93.0 & 74.9 & 96.6 & 49.9 & 87.3 \\
\bottomrule
\end{tabular}
\end{table*}

\paragraph{Anchor density and noise}
More target anchors improve the frozen WallPath-PI estimator without retraining, and its error rises monotonically as synthetic noise on the anchors grows (Supplementary Table~\ref{tab:robustness}). Both experiments use the Task~1 model trained with \(1\%\) source anchors. On Task~2, the three-seed mean full-grid RMSE falls from \(5.429\)~dB at \(0.5\%\) target anchors, a median of 264 anchors per map, to \(4.819\)~dB at \(1\%\) and \(3.932\)~dB at \(5\%\), and Task~3 follows the same trend. At \(1\%\) anchors, Gaussian noise with a standard deviation of \(4\)~dB raises the Task~2 RMSE from \(4.819\) to \(5.275\)~dB and the Task~3 RMSE for seed~11 from \(5.299\) to \(5.713\)~dB. The Task~3 conditions with \(5\%\) anchors or added noise use seed~11 only. Where all three seeds are available, the largest spread of the per-seed changes, each relative to that seed's own reference, is \(0.056\)~dB, on Task~2 at \(5\%\) anchors (Supplementary Section~\ref{sec:supp-robustness}). Matched sweeps were not run for the competing methods, so these experiments characterize WallPath-PI alone.

\paragraph{Measured 3.5~GHz data}
\label{sec:external-grouped-results}
On the independently measured 3.5~GHz data, the most accurate method changes with the evaluation protocol (Table~\ref{tab:external-compact-main}). All models are refitted on the measured data, so these results do not test frozen transfer. Direct RF is most accurate under the random split, with \(6.364\)~dB RMSE. When a configuration is withheld, the two residual variants lead, with \(6.974\)~dB for WallPath-RF and \(7.040\)~dB for WallPath-PI against \(7.097\) and \(7.148\)~dB for the direct ensembles. When a whole scenario is withheld, the fitted multi-wall model alone is most accurate, with a pooled RMSE of \(10.083\)~dB. In few-shot adaptation, the bias-calibrated multi-wall model and Direct ExtraTrees with anchors are nearly tied at \(1\%\) anchors (\(9.036\) and \(9.044\)~dB), Direct ExtraTrees leads at \(5\%\) and \(10\%\), and WallPath-PI improves from \(9.857\) to \(7.539\)~dB as the anchors increase. Supplementary Sections~\ref{sec:supp-s3-6} and~\ref{sec:supp-s3-7} give the full grouped and few-shot results.

\begin{table*}[tbp]
\centering
\caption{Pooled point-level RMSE (dB) on the measured 3.5~GHz data, averaged over three seeds. All models are fitted on the measured data. In the few-shot columns, which withhold a scenario, the learned estimators are refitted with the target anchors, the multi-wall and log-distance models add a bias fitted on them, and only non-anchor observations are scored. Bold marks the lowest value in each column.}
\label{tab:external-compact-main}
\footnotesize
\setlength{\tabcolsep}{7pt}
\begin{tabular}{lcccccc}
\toprule
& \multicolumn{3}{c}{Measured-data splits} & \multicolumn{3}{c}{Scenario-held-out few-shot} \\
\cmidrule(lr){2-4}\cmidrule(lr){5-7}
Method & Random & Config. & Scenario & 1\% & 5\% & 10\% \\
\midrule
WallPath-PI & 6.493 & 7.040 & 10.957 & 9.857 & 8.246 & 7.539 \\
WallPath-RF & 6.450 & \textbf{6.974} & 11.100 & 9.834 & 8.294 & 7.590 \\
Direct RF & \textbf{6.364} & 7.097 & 10.892 & 9.293 & 8.047 & 7.557 \\
Direct ExtraTrees & 6.643 & 7.148 & 11.143 & 9.044 & \textbf{7.882} & \textbf{7.432} \\
Multi-wall & 7.059 & 7.383 & \textbf{10.083} & \textbf{9.036} & 8.345 & 8.275 \\
Log-distance & 9.997 & 10.149 & 14.995 & 9.203 & 8.487 & 8.482 \\
\bottomrule
\end{tabular}
\end{table*}
\section{Discussion}
\label{sec:discussion}

Under frozen transfer, the prediction target matters more than accuracy on the source condition (Section~\ref{sec:rq1}). Log-distance direct ExtraTrees, the most accurate ExtraTrees model on Task~1, has the highest Task~3 RMSE of the learned methods in Table~\ref{tab:transfer-main}, whereas its residual counterpart, almost as accurate on Task~1, is the most accurate tree-based method on both transfer tasks. The error decomposition explains most of this difference (Section~\ref{sec:rq2}). A learner trained at one frequency and antenna does not reproduce the level of a map at another, whereas the prior, whose intercept is refitted to the anchors of each target map, takes up that level. A map-level bias fitted on the anchors recovers much of the same correction, but WallPath-PI stays ahead of its bias-corrected direct counterpart, and both residual ExtraTrees learners also lower the within-map error. An analytic prior evaluated at the query frequency has likewise been observed to absorb the dominant frequency scaling of path loss in ray-traced scenes~\cite{hussain_2026_zero_shot_frequency}. Refitting the prior to sparse measurements lets it absorb building- and antenna-specific levels as well.

The gain is conditional. In the multi-wall ablation, it depends strongly on the inputs that carry the anchor residuals, without which the frozen learner can become less accurate than its own prediction base (Section~\ref{sec:rq3}). Among the tree ensembles of Table~\ref{tab:offset-decomposition}, it also appears only where the direct transfer error carries a large offset. The random forest has smaller offsets, gains nothing from the residual target, and is competitive with WallPath-PI after level correction alone. The multi-wall form of the prior, by contrast, is not needed, since a log-distance prior transfers better and explicit wall inputs add little. WallPath-PI nevertheless keeps the multi-wall prior, because its configuration was fixed before any transfer evaluation (Section~\ref{sec:model-selection-history}), and adopting the log-distance version after seeing its transfer results would select the method on the evaluation data.

The benefit grows with the extent of the shift (Section~\ref{sec:rq4}). Because Tasks~2 and~3 share the Ant1 conditions, the larger gain on Task~3 comes with the added Ant2--Ant5 cases and does not show that antenna variation is intrinsically harder than frequency variation. At a new site, frequency, or antenna configuration, the results favor measuring a small fraction of the map, refitting a simple propagation prior to these measurements, and letting a learner trained elsewhere predict only the residual. On the measured data, where every model is refitted, the ranking of the methods changes with the evaluation protocol and the anchor budget, so the advantage of the frozen residual formulation should not be assumed for learners that are refitted at each site.

\subsection{Limitations and scope of the claim}
\label{sec:discussion-limitations}

The dense benchmark has only five held-out buildings, all from one benchmark family. Building-cluster intervals are thus exploratory, and on Task~2 the interval for the RMSE advantage of WallPath-PI over uncorrected Direct RF includes zero under non-anchor scoring (Section~\ref{sec:rq4}). Preliminary Task~1 results on B21--B25 were also known when the final and transfer experiments were planned, so these buildings, although held out from training and from the selection of the WallPath-PI configuration, are not a blind test set (Section~\ref{sec:model-selection-history}). The measured data broaden the evidence only in part, because they are pointwise and are used to refit the models, and frozen transfer to independently surveyed buildings remains to be tested.

The physical model is simplified. Interface descriptors are not ground-truth material labels, and the two-dimensional multi-wall prior models neither full-wave propagation nor antenna patterns and has no explicit frequency-dependent material law. It is not the best prior for these data, and no site-specific simulator was compared. Because the formulation needs only a prior that anchors can refit, richer priors, such as frequency-dependent material models, could be substituted within it.

The anchors are idealized. Each target map is assumed to be partly measured, so the results describe neither zero-shot prediction nor a learner refitted on target data. Anchors are placed at random, and optimized or biased placement, missing geometry, and systematic measurement error were not studied. Matched sensitivity sweeps were not run for the competing methods, and several Task~3 sweep conditions used a single seed (Section~\ref{sec:rq4}). Part of the control evidence is also retrospective. The direct log-distance control and the three-seed version of the wall-removal control were completed after the other results were known. Their configurations and contrasts were fixed before these last runs (Section~\ref{sec:model-selection-history}). Tree-based and neural results come from separate implementations, so comparisons between the two groups are descriptive.
\section{Conclusion}
\label{sec:conclusion}

This work proposed propagation-guided residual learning from sparse measurements, in which a sparse set of measured pixels refits a propagation prior on each target map and a frozen learner predicts only the residual. For ExtraTrees and a U-Net kept frozen under a change of carrier frequency or antenna, this residual target transferred better than predicting the path loss itself. On five held-out buildings of the ICASSP 2025 benchmark and with identical inputs, the residual target lowered transfer RMSE by \(12.7\%\) to \(31.5\%\) for ExtraTrees with the multi-wall prior of WallPath-PI, by \(28.6\%\) to \(55.3\%\) with a log-distance prior, and by \(27.8\%\) to \(38.1\%\) for a U-Net. Without a frequency or antenna change, it gave ExtraTrees no advantage. For ExtraTrees, most of the gain comes from map-level offsets, which the frozen direct learners leave in place and the refitted prior absorbs. In the multi-wall ablation, the gain depended strongly on the residual context, and it did not extend to every learner, since the residual target raised the error of a random forest. The gain did not require the multi-wall prior, and explicit wall and interface inputs improved the log-distance residual learner by only \(1.4\%\) to \(4.6\%\).

These results rest on five held-out buildings from one benchmark family, so the building-level evidence is exploratory. On Task~2, WallPath-PI also has a higher RMSE than Direct RF in line-of-sight and wall/interface pixels, and the two-dimensional priors model neither full-wave propagation nor antenna patterns. On independent 3.5~GHz measurements, with all models refitted, the ranking of the methods changes with the evaluation protocol and the target-anchor budget. For practical use, the benchmark results favor refitting a simple propagation prior to the sparse measurements at a new site and letting a suitable learner predict only the residual. The most informative next test is frozen transfer to independently surveyed buildings with dense measured maps and anchors placed where access allows.

\section*{CRediT authorship contribution statement}

Dinanath Padhya and Pankaj Bhatt: Conceptualization, Data curation, Formal analysis, Investigation, Methodology, Project administration, Software, Validation, Visualization, Writing -- original draft, Writing -- review \& editing.

\section*{Funding}

This research did not receive any specific grant from funding agencies in the public, commercial, or not-for-profit sectors.

\section*{Declaration of competing interest}

The authors declare that they have no known competing financial interests or personal relationships that could have appeared to influence the work reported in this article.

\section*{Data availability}

The datasets analyzed in this work are available from their original sources as cited in the manuscript, subject to their respective access terms. The implementation code, experimental configurations, and supporting results are available from the corresponding author upon reasonable request.

\section*{Declaration of Generative AI and AI-assisted technologies in the writing process}

The authors acknowledge the use of ChatGPT (OpenAI) as an assistive tool for literature discovery, identification and synthesis of relevant studies, code development, manuscript drafting, and refinement of language, clarity, and readability. The tool was used under the authors' supervision, and its outputs were reviewed and verified by the authors. The authors take full responsibility for the technical content, experimental results, scholarly contributions, and conclusions of this article.

\FloatBarrier
\setlength{\bibsep}{2pt plus 1pt minus 1pt}
\bibliographystyle{elsarticle-num}
\bibliography{references}

\clearpage
\onecolumn
\begin{center}
  \rule{\textwidth}{0.6pt}\vspace{0.6em}
  {\Large\bfseries Supplementary Material\par}
  \vspace{0.35em}
  {\normalsize Propagation-Guided Residual Learning from Sparse Measurements for Indoor Path-Loss Maps across Unseen Frequencies and Antennas\par}
  \vspace{0.25em}
  {\small Dinanath Padhya and Pankaj Bhatt\par}
  \vspace{0.4em}\rule{\textwidth}{0.6pt}
\end{center}
\vspace{0.8em}

\setcounter{section}{0}
\setcounter{subsection}{0}
\setcounter{table}{0}
\setcounter{figure}{0}
\setcounter{equation}{0}
\renewcommand{\thesection}{S\arabic{section}}
\renewcommand{\thesubsection}{\thesection.\arabic{subsection}}
\renewcommand{\thetable}{S\arabic{table}}
\renewcommand{\thefigure}{S\arabic{figure}}
\renewcommand{\theequation}{S\arabic{equation}}
\renewcommand{\theHsection}{S\arabic{section}}
\renewcommand{\theHsubsection}{S\arabic{section}.\arabic{subsection}}
\renewcommand{\theHtable}{S\arabic{table}}
\renewcommand{\theHfigure}{S\arabic{figure}}
\renewcommand{\theHequation}{S\arabic{equation}}

\section{Detailed Experimental Protocol}
\label{sec:supp-detailed-protocol}

\subsection{Dense-map preprocessing}
\label{sec:supp-s1-1}

Preprocessing keeps the original raster dimensions, the building, antenna, and frequency identifiers, the transmitter coordinates, the valid-pixel mask, and the dense path-loss target, together with the coordinate convention of the released data. The distance channel of the release is not passed to the learned estimators. Distance is instead recomputed from the transmitter position and the spatial resolution, with a minimum physical distance of \(0.25\)~m. A transmitter coordinate that lies slightly outside a raster is moved onto the raster edge only when the displacement is at most five pixels, and larger deviations are treated as errors and not corrected.

Reflectance and transmittance are treated as measures of interface strength, from which structural descriptors are derived, and not as ground-truth material classes. The multi-wall representation uses \(J=3\) interface classes. For each raster, the nonzero interface pixels are binned at the one-third and two-thirds quantiles of \( |R|+|T| \), where \(R\) and \(T\) are the supplied reflectance and transmittance values. If fewer than three distinct nonzero strengths are present, all interface pixels are assigned to the first class. Section~\ref{sec:supp-s1-2} lists the per-pixel features computed from these inputs.

\subsection{Sparse residual representation and model inputs}
\label{sec:supp-s1-2}

For a given anchor set, the analytic prior, log-distance or multi-wall, is fitted to the anchor values alone. All dense-map experiments use the reference distance \(d_0=1\)~m and the ridge penalty \(\alpha=10^{-6}\). Both are fixed constants and were not tuned. For a map with valid receiver pixels \(\Omega_s\) and anchor rate \(\rho\), the anchor mask selects \(\max\{16,\lceil \rho\lvert\Omega_s\rvert\rceil\}\) anchors, capped at \(\lvert\Omega_s\rvert\), and residuals are defined relative to the fitted prior. For query pixel \(\mathbf{u}\) and anchor \(\mathbf{a}\), with positions in pixel coordinates, the inverse-distance weight is
\[
w(\mathbf{u},\mathbf{a})
=
\left[
\max
\left\{
\lVert\mathbf{u}-\mathbf{a}\rVert_2^2,
\varepsilon^2
\right\}
\right]^{-p/2},
\]
with exponent \(p=2\) and numerical constant \(\varepsilon=10^{-6}\)~\cite{shepard_1968_interpolation}. At a query that coincides with an anchor to within \(\varepsilon\), the reconstruction returns the observed anchor value exactly. Elsewhere, the interpolated anchor residual is added to the fitted multi-wall prediction:
\[
\widehat{L}_{s}^{\mathrm{MW\text{-}IDW}}(\mathbf{u})
=
\widehat{L}_{s}^{\mathrm{MW}}(\mathbf{u})
+
\widetilde{r}_{s}^{\mathrm{IDW}}(\mathbf{u}).
\]

The sparse-anchor representation contains this interpolated residual, the residual values of the four nearest anchors, the corresponding four raster distances, and the anchor density, the fraction of valid pixels that are anchors. Beyond these, the complete feature set contains normalized receiver coordinates, physical and logarithmic transmitter distance, free-space path loss, Bresenham line-of-sight status~\cite{bresenham_1965_plotter}, wall count and fraction, interface-class counts, reflectance and transmittance sums along the ray, and the free-space, log-distance, multi-wall, and multi-wall residual-IDW predictions, the first of which repeats the free-space path-loss feature. Carrier frequency is not supplied as a categorical identifier. It reaches the features through the free-space path loss and through the supplied transmittance values, which vary with frequency and enter both the interface classes and the transmittance sums. Antenna identity, radiation pattern, orientation, and polarization are not included. WallPath-PI and WallPath-RF predict residual path loss from this representation, whereas Direct ExtraTrees and Direct RF receive the same complete feature set but predict path loss directly.

The complete set has 27 features. The six inputs of the residual context, omitted in the factorial ablation (Section~\ref{sec:rq3} of the main text), are the interpolated anchor residual \(\widetilde{r}_{s}^{\mathrm{IDW}}\), the residuals of the four nearest anchors, and the multi-wall residual-IDW prediction \(\widehat{L}_{s}^{\mathrm{MW\text{-}IDW}}\). The log-distance controls build the same set with the refitted log-distance prior in place of the multi-wall prior. Their anchor residuals are taken relative to the log-distance prior, and the multi-wall and multi-wall residual-IDW predictions are omitted, which leaves 25 features. The residual and direct log-distance ExtraTrees use these 25 features. The control without explicit wall inputs further removes the line-of-sight status, the wall count and fraction, the three interface-class counts, and the transmittance and reflectance sums, which leaves 17.

WallPath-Calibrated begins from \(\widehat{L}_{s}^{\mathrm{MW\text{-}IDW}}\) and defines
\[
\delta_s(\mathbf{u})
=
L_s(\mathbf{u})
-
\widehat{L}_{s}^{\mathrm{MW\text{-}IDW}}(\mathbf{u}).
\]
An ExtraTrees model \(g_{\psi}\), with fitted parameters \(\psi\), predicts this remaining correction:
\[
\widehat{L}_{s}^{\mathrm{cal}}(\mathbf{u})
=
\widehat{L}_{s}^{\mathrm{MW\text{-}IDW}}(\mathbf{u})
+
g_{\psi}
\left(
\boldsymbol{\phi}^{\mathrm{cal}}_s(\mathbf{u})
\right).
\]
The restricted feature vector \(\boldsymbol{\phi}^{\mathrm{cal}}_s\) keeps the geometry, the interface descriptors, the nearest-anchor distances, the anchor density, and the baseline predictions. It excludes the interpolated anchor residual and the nearest-anchor residual values, while the multi-wall residual-IDW reconstruction serves as the fixed base prediction. WallPath-Calibrated also keeps the multi-wall residual-IDW prediction as an input, which factorial cell~D (Table~\ref{tab:factorial-ablation} of the main text) excludes, so the two configurations use 22 and 21 input features, and their ExtraTrees estimators use different random seeds.

The path-loss values of the release lie within 13--160~dB. Pixels whose target lies at the upper limit are kept in every reported metric, and no prediction is clipped. At most 1000 valid receiver pixels are sampled from each source-task training map. Random forests use 100 trees, maximum depth 18, and minimum leaf size 1~\cite{breiman_2001_random_forests}, and ExtraTrees models use 150 trees, maximum depth 20, and minimum leaf size 1~\cite{geurts_2006_extra_trees}.

\subsection{Frozen transfer}
\label{sec:supp-s1-3}

For Tasks~2 and~3, the Task~1 estimator fitted for each anchor seed is applied unchanged, and no learned estimator is fitted on target data. Target anchors refit the analytic prior and recompute the map-specific anchor-distance and residual-interpolation features, but the parameters of the random forest or ExtraTrees stay fixed, and dense target values outside the anchors are used only for scoring. The tree hyperparameters were fixed before any transfer evaluation.

\subsection{Measured-data cleaning and grouped evaluation}
\label{sec:supp-s1-4}

The measured 3.5~GHz release contains 2293 records from three indoor scenarios, the Communications Section (Comms), the Central Library (Library), and the Solid State Electronics students' building (SSE). Each scenario was measured in two antenna configurations, C1, with both antennas at a height of 1.5~m, and C2, with the transmitter antenna at 1.925~m and the receiver antenna at 0.71~m. Five records are excluded instead of being corrected or imputed. Three trailing rows contain invalid target or distance values, the Comms-C2 record C-36 has a recorded path loss of \(-60\)~dB, and the Comms-C2 record P-19 lacks the required glass-wall count. Where a source file has no elevator column at all, no elevator obstruction is assumed, whereas a single missing value in a required structural field removes that record. The cleaned dataset contains 2288 observations, 1387 from Comms, 687 from Library, and 214 from SSE, of which 1168 come from configuration C1 and 1120 from C2. Because the release is pointwise and lacks reliable numeric receiver coordinates, spatial IDW is not used, and all measured-data models are fitted independently of the ICASSP experiments.

Leave-configuration-out alternately withholds C1 and C2 while retaining scenario indicators, and leave-scenario-out withholds Comms, Library, and SSE in three fixed folds while retaining configuration indicators. Only log-distance and the structural counts enter the multi-wall model, which receives no scenario or configuration indicator. Standard deviations over seeds 11, 22, and 33 reflect partition and estimator randomness for the random split, estimator randomness alone for the grouped splits, and anchor selection for few-shot adaptation. Pooled metrics weight observations equally, whereas macro metrics weight held-out folds equally. In all measured-data experiments, including few-shot adaptation, the direct and residual random-forest and ExtraTrees estimators use 200 trees, maximum depth 16, and minimum leaf size 2, unlike the dense-map settings of Section~\ref{sec:supp-s1-2}.

\subsection{Measured-data few-shot protocol}
\label{sec:supp-s1-5}

Few-shot adaptation is applied only to the held-out scenario in each leave-scenario-out fold, at anchor rates \(0.01\), \(0.05\), and \(0.10\), with anchor seeds 11, 22, and 33 and model seed 11. A held-out scenario with \(n\) observations receives \(K=\min(n-1,\max(1,\operatorname{round}(\rho n)))\) anchors at rate \(\rho\), a rule that differs from the dense-map rule of Section~\ref{sec:dense-map-benchmark} of the main text. Across the three rates, the anchor counts are 14/69/139 for Comms, 7/34/69 for Library, and 2/11/21 for SSE, and every selected target anchor is excluded from scoring.

The log-distance linear model and the ridge-fitted multi-wall model are fitted on the source-scenario observations only and keep their coefficients during few-shot adaptation. For each selection of target anchors, WallPath-PI and WallPath-RF are refitted on the source observations together with the target anchors, with regression targets equal to path loss minus the prediction of the unchanged source-fitted multi-wall model. Direct ExtraTrees and Direct RF are refitted on the same observations with path loss as the target. These pointwise residual estimators use the available measured features, not the dense-grid residual-context channels of the ICASSP experiments, and no non-anchor target label is used during fitting. The uncalibrated log-distance and multi-wall predictions remain zero-shot references, and their bias-calibrated variants add the mean residual over the target anchors without updating the baseline coefficients.

\subsection{Fixed evaluation settings}
\label{sec:supp-s1-6}

Building partitions, anchor masks, and random seeds are fixed for each experiment. Target features are computed only from the anchors and the structural inputs, and the parameters of the learned estimators stay fixed during dense-map transfer.

\subsection{Metric definitions and aggregation}
\label{sec:supp-s1-7}

For dense map \(s\), the prediction error at receiver pixel \(\mathbf{u}\) is \(e_s(\mathbf{u})=\widehat{L}_s(\mathbf{u})-L_s(\mathbf{u})\), the predicted minus the true path loss, defined on the valid receiver set \(\Omega_s\). The headline metrics are
\[
\mathrm{RMSE}_s
=
\sqrt{
\frac{1}{|\Omega_s|}
\sum_{\mathbf{u}\in\Omega_s}
e_s(\mathbf{u})^2
},
\qquad
\mathrm{MAE}_s
=
\frac{1}{|\Omega_s|}
\sum_{\mathbf{u}\in\Omega_s}
|e_s(\mathbf{u})|,
\]
and
\[
\mathrm{P90}_s
=
Q_{0.90}
\left(
\left\{
|e_s(\mathbf{u})|:
\mathbf{u}\in\Omega_s
\right\}
\right),
\]
where \(Q_{0.90}\) denotes the 90th percentile. Metrics are first computed independently for each map and then averaged across evaluation maps, and the final dense-map tables report the mean and sample standard deviation (SD) of these map-averaged values across anchor seeds. Regional and non-anchor diagnostics replace \(\Omega_s\) with the corresponding pixel subset.
\section{Neural Models}
\label{sec:supp-neural-protocol}

\subsection{Matched direct and residual U-Net models}

The matched neural models share a convolutional encoder--decoder with five resolution levels of widths 32, 64, 128, 256, and 512, skip connections, same-padded \(3\times3\) convolutions with group normalization~\cite{wu_he_2018_group_normalization}, and a linear regression output, giving 7\,770\,241 parameters per model. The architecture is a U-Net-style regression model~\cite{ronneberger_2015_unet}, not an implementation of RadioUNet. Both U-Nets receive the 27 WallPath-PI feature rasters together with an explicit anchor mask, and the source training loss is masked to the valid non-anchor pixels. The direct model predicts path loss and the residual model a correction to the refitted multi-wall prior, so the pair differs in the prediction target while sharing the feature representation and the anchor protocol.

Training durations were selected on the source buildings alone, with seed~11. Both models were trained on B1--B16 and validated on B17--B20 by mean per-map non-anchor RMSE, with the learning rate halved on validation plateaus and early stopping after ten epochs without improvement, within a limit of 60 epochs. Selection gave 36 epochs for the direct U-Net and 45 for the residual U-Net, at validation non-anchor RMSE of \(2.278\) and \(2.181\)~dB, and neither run reached the limit. Final models were then trained on Task~1 buildings B1--B20 for seeds 11, 22, and 33, following the per-epoch learning rates of the selection run, and evaluated on held-out buildings B21--B25. Training used AdamW~\cite{loshchilov_hutter_2019_adamw} with an initial learning rate of \(10^{-3}\), weight decay \(10^{-4}\), and gradient-norm clipping at 5. Each epoch drew one random \(256\times256\) crop from every training map, the targets were divided by 40~dB for training, and dense predictions averaged overlapping \(256\times256\) tiles with a stride of 128 pixels.

Under target transfer, the learned weights remain frozen, and the sparse target anchors determine the map-specific features. A separate control, the bias-corrected direct U-Net, adds the mean observed-minus-predicted error over all target anchors, computed without cross-fitting. Full-grid and non-anchor scores are reported separately.

\subsection{RadioUNet-S indoor adaptation}

The RadioUNet-S comparison adapts the authors' published implementation~\cite{levie_2021_radiounet}, in which two cascaded U-Nets are trained in successive stages, to the indoor benchmark. Its five raster channels represent reflectance, transmittance, transmitter location, sparse observed gain, and the anchor mask, and the gain target is represented as \(160-L\), with \(L\) in dB. Because the adaptation uses native-resolution crops and padded tiles, valid-pixel loss, and a batch size of one, it is not an exact reproduction of the original published dataset or input protocol. Its input representation also differs from the feature rasters supplied to the matched U-Net models, so identical sparse-anchor budgets do not imply identical model inputs or optimization budgets.

Source-only model selection used seed~11, with B1--B16 for training and B17--B20 for validation, and scored mean per-map non-anchor RMSE. Both stages used Adam~\cite{kingma_ba_2015_adam} with a learning rate of \(10^{-4}\), reduced tenfold every 30 epochs, and the second stage trained the second U-Net with the first held fixed. The first stage was trained for 50 epochs and the second for 70, and the selected durations were 40 and 68 epochs. At epoch 68 the validation error had flattened (\(2.799\)~dB against \(2.800\)~dB at epoch 70). Final models were trained on B1--B20 with these durations for seeds 11, 22, and 33, and Task~2 and Task~3 predictions used the frozen source-trained weights.

\subsection{Scope of the neural comparisons}

The neural models and WallPath-PI are evaluated with separate implementations, on the same held-out buildings and with the same per-map \(1\%\) anchor masks. For every neural model, the Task~2 values are means over the 750 Ant1 maps within the Task~3 evaluation, which are exactly the Task~2 maps. Because the model inputs and training procedures differ, cross-method comparisons are descriptive and are not strictly paired statistical tests.
\section{Extended Results}
\label{sec:supp-extended-results}

\subsection{Task~1 MAE and tail error}

Table~\ref{tab:task1-mae-p90} gives the Task~1 MAE and P90 error under full-grid and non-anchor scoring, for the methods and anchor rates of Table~\ref{tab:task1-rmse} of the main text. The direct ensembles keep a small advantage at the two sparsest rates. Direct RF gives the lowest MAE at \(\rho=0.005\) and \(0.010\), and the lowest P90 error belongs to Direct ExtraTrees at \(\rho=0.005\) and to Direct RF at \(\rho=0.010\). At \(\rho=0.05\) and \(0.10\), WallPath-PI gives the lowest MAE and P90 error, although Direct ExtraTrees remains the most accurate in RMSE.

\begin{table}[t]
\centering
\caption{Task~1 mean per-map MAE and P90 absolute error (dB) on B21--B25 by anchor rate $\rho$, under full-grid and non-anchor scoring, as mean $\pm$ SD over the three anchor seeds. Bold marks the lowest value among these methods at each rate in each panel.}
\label{tab:task1-mae-p90}
\footnotesize
\setlength{\tabcolsep}{10pt}
\begin{tabular}{lcccc}
\toprule
Method & 0.005 & 0.010 & 0.050 & 0.100 \\
\midrule
\multicolumn{5}{l}{\textit{Full-grid MAE}} \\
WallPath-PI & 2.228 $\pm$ 0.002 & 1.921 $\pm$ 0.006 & \textbf{1.324 $\pm$ 0.003} & \textbf{1.084 $\pm$ 0.001} \\
Direct RF & \textbf{2.156 $\pm$ 0.006} & \textbf{1.898 $\pm$ 0.004} & 1.369 $\pm$ 0.004 & 1.137 $\pm$ 0.002 \\
Direct ExtraTrees & 2.168 $\pm$ 0.011 & 1.908 $\pm$ 0.010 & 1.395 $\pm$ 0.004 & 1.180 $\pm$ 0.004 \\
Multi-wall residual IDW & 2.734 $\pm$ 0.004 & 2.458 $\pm$ 0.004 & 1.985 $\pm$ 0.005 & 1.796 $\pm$ 0.000 \\
IDW & 3.511 $\pm$ 0.001 & 3.119 $\pm$ 0.005 & 2.470 $\pm$ 0.003 & 2.224 $\pm$ 0.003 \\
Multi-wall & 4.596 $\pm$ 0.011 & 4.559 $\pm$ 0.003 & 4.545 $\pm$ 0.003 & 4.544 $\pm$ 0.002 \\
Log-distance & 6.029 $\pm$ 0.002 & 6.009 $\pm$ 0.004 & 5.993 $\pm$ 0.001 & 5.991 $\pm$ 0.001 \\
\midrule
\multicolumn{5}{l}{\textit{Non-anchor MAE}} \\
WallPath-PI & 2.237 $\pm$ 0.002 & 1.937 $\pm$ 0.006 & \textbf{1.382 $\pm$ 0.003} & \textbf{1.187 $\pm$ 0.001} \\
Direct RF & \textbf{2.164 $\pm$ 0.006} & \textbf{1.911 $\pm$ 0.004} & 1.422 $\pm$ 0.004 & 1.240 $\pm$ 0.003 \\
Direct ExtraTrees & 2.175 $\pm$ 0.011 & 1.921 $\pm$ 0.010 & 1.443 $\pm$ 0.004 & 1.275 $\pm$ 0.004 \\
Multi-wall residual IDW & 2.748 $\pm$ 0.004 & 2.483 $\pm$ 0.004 & 2.089 $\pm$ 0.005 & 1.996 $\pm$ 0.000 \\
IDW & 3.529 $\pm$ 0.001 & 3.151 $\pm$ 0.005 & 2.600 $\pm$ 0.003 & 2.471 $\pm$ 0.003 \\
Multi-wall & 4.597 $\pm$ 0.011 & 4.560 $\pm$ 0.003 & 4.545 $\pm$ 0.002 & 4.545 $\pm$ 0.001 \\
Log-distance & 6.030 $\pm$ 0.002 & 6.009 $\pm$ 0.004 & 5.994 $\pm$ 0.001 & 5.991 $\pm$ 0.001 \\
\midrule
\multicolumn{5}{l}{\textit{Full-grid P90 absolute error}} \\
WallPath-PI & 5.422 $\pm$ 0.009 & 4.808 $\pm$ 0.016 & \textbf{3.480 $\pm$ 0.006} & \textbf{2.906 $\pm$ 0.000} \\
Direct RF & 5.357 $\pm$ 0.028 & \textbf{4.776 $\pm$ 0.016} & 3.527 $\pm$ 0.010 & 2.978 $\pm$ 0.007 \\
Direct ExtraTrees & \textbf{5.355 $\pm$ 0.031} & 4.781 $\pm$ 0.030 & 3.553 $\pm$ 0.011 & 3.027 $\pm$ 0.010 \\
Multi-wall residual IDW & 6.147 $\pm$ 0.003 & 5.586 $\pm$ 0.019 & 4.578 $\pm$ 0.011 & 4.232 $\pm$ 0.003 \\
IDW & 7.813 $\pm$ 0.014 & 6.938 $\pm$ 0.016 & 5.496 $\pm$ 0.008 & 5.038 $\pm$ 0.007 \\
Multi-wall & 9.417 $\pm$ 0.019 & 9.372 $\pm$ 0.011 & 9.336 $\pm$ 0.019 & 9.343 $\pm$ 0.005 \\
Log-distance & 12.172 $\pm$ 0.013 & 12.126 $\pm$ 0.003 & 12.095 $\pm$ 0.009 & 12.089 $\pm$ 0.004 \\
\midrule
\multicolumn{5}{l}{\textit{Non-anchor P90 absolute error}} \\
WallPath-PI & 5.434 $\pm$ 0.009 & 4.832 $\pm$ 0.016 & \textbf{3.587 $\pm$ 0.005} & \textbf{3.107 $\pm$ 0.001} \\
Direct RF & 5.369 $\pm$ 0.027 & \textbf{4.798 $\pm$ 0.015} & 3.626 $\pm$ 0.011 & 3.170 $\pm$ 0.006 \\
Direct ExtraTrees & \textbf{5.365 $\pm$ 0.031} & 4.801 $\pm$ 0.030 & 3.647 $\pm$ 0.011 & 3.208 $\pm$ 0.010 \\
Multi-wall residual IDW & 6.160 $\pm$ 0.003 & 5.611 $\pm$ 0.019 & 4.682 $\pm$ 0.011 & 4.434 $\pm$ 0.003 \\
IDW & 7.827 $\pm$ 0.014 & 6.965 $\pm$ 0.017 & 5.603 $\pm$ 0.008 & 5.236 $\pm$ 0.008 \\
Multi-wall & 9.419 $\pm$ 0.019 & 9.373 $\pm$ 0.011 & 9.337 $\pm$ 0.017 & 9.345 $\pm$ 0.003 \\
Log-distance & 12.173 $\pm$ 0.013 & 12.127 $\pm$ 0.002 & 12.095 $\pm$ 0.008 & 12.089 $\pm$ 0.002 \\
\bottomrule
\end{tabular}
\end{table}

\subsection{Paired map-level transfer results}
\label{sec:supp-s3-2}

On Task~2, WallPath-PI has lower MAE than Direct RF on 516 of 750 maps but lower RMSE on only 374 maps and lower P90 error on 332 maps. Its mean paired differences nevertheless favor it by \(0.108\)~dB in RMSE, \(0.174\)~dB in MAE, and \(0.294\)~dB in P90 error. The Task~2 advantage thus comes from the sizes of the improvements and degradations, not from an advantage on every map, and WallPath-PI gives the lower task-level mean for all three anchor seeds.

Task~3 shows broader consistency. WallPath-PI gives lower RMSE on 4844 of 5550 maps (\(87.3\%\)), lower MAE on 5230 maps (\(94.2\%\)), and lower P90 error on 4792 maps (\(86.3\%\)). It wins all three seed-level comparisons for each metric, with mean paired advantages over Direct RF of \(0.552\), \(0.579\), and \(0.998\)~dB. On both tasks, repeated anchor seeds measure stability over the same maps, not uncertainty over independently sampled buildings.

\subsection{Representative qualitative transfer cases}
\label{sec:supp-qualitative-transfer}

\begin{figure}[tbp]
    \centering
    \includegraphics[width=\textwidth]{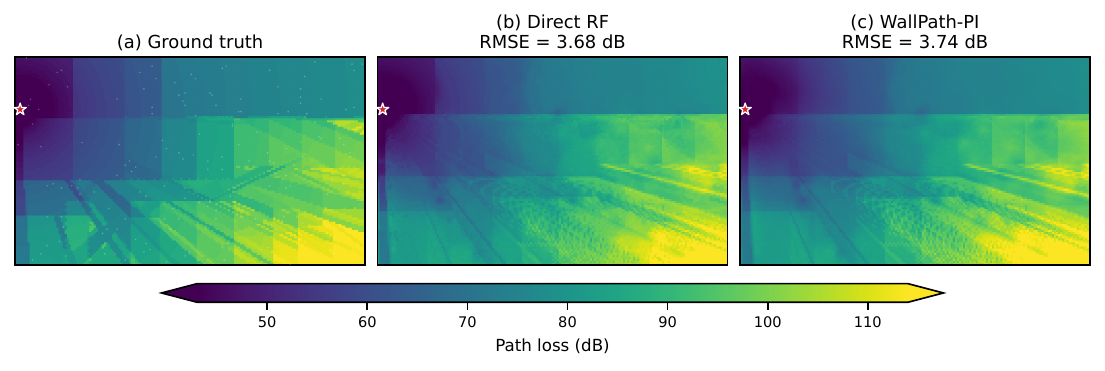}

    \vspace{0.4em}

    \includegraphics[width=0.72\textwidth]{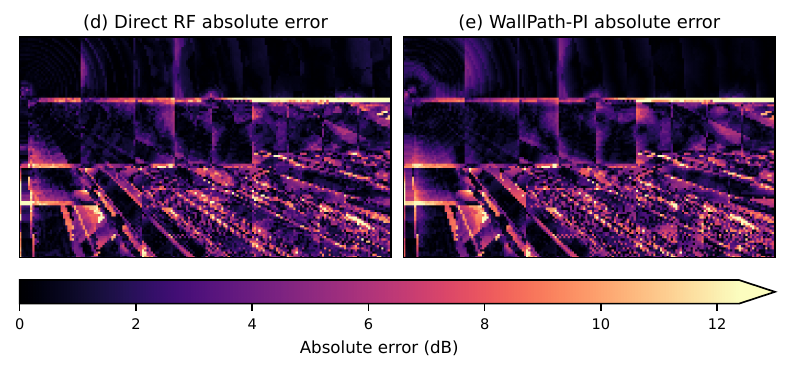}
    \caption{Source-like example \texttt{B21\_Ant1\_f1\_S36} at \(1\%\) anchors, the lower-median case for anchor seed~11, where Direct RF obtains \(3.68\)~dB RMSE and WallPath-PI \(3.74\)~dB. Panels, markers, and color scales are as in Figure~\ref{fig:task3-qualitative-additional-antenna} of the main text.}
    \label{fig:supp-source-like-qualitative}
\end{figure}

\begin{figure}[tbp]
    \centering
    \includegraphics[width=\textwidth]{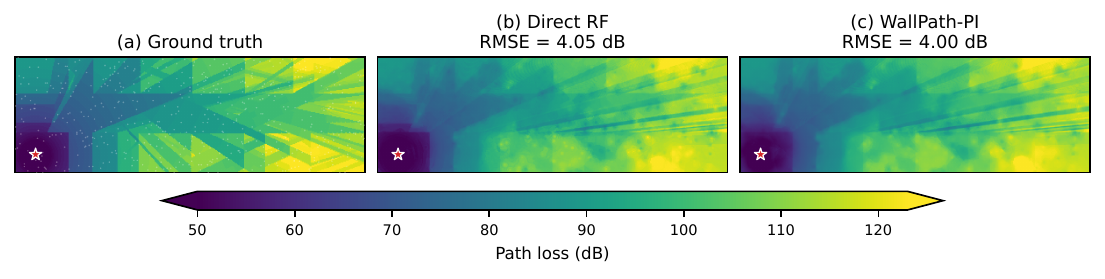}

    \vspace{0.4em}

    \includegraphics[width=0.72\textwidth]{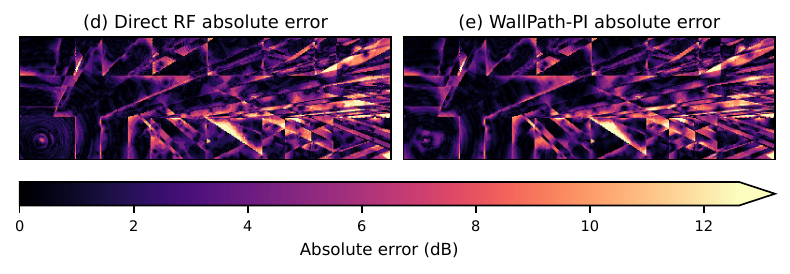}
    \caption{Frequency-shift example \texttt{B22\_Ant1\_f2\_S37} at \(1\%\) anchors, the lower-median case for anchor seed~11, where Direct RF obtains \(4.05\)~dB RMSE and WallPath-PI \(4.00\)~dB. Panels, markers, and color scales are as in Figure~\ref{fig:task3-qualitative-additional-antenna} of the main text.}
    \label{fig:supp-frequency-shift-qualitative}
\end{figure}

The additional-antenna example in Figure~\ref{fig:task3-qualitative-additional-antenna} of the main text and Figures~\ref{fig:supp-source-like-qualitative} and \ref{fig:supp-frequency-shift-qualitative} were chosen by a fixed rule, as the map with the lower-median paired RMSE difference for anchor seed~11 within the additional-antenna, source-like, and frequency-shift conditions, respectively, so they are not best-case examples. All three use \(1\%\) anchors and the same frozen Task~1 estimators as the main transfer evaluation. Within each figure, all prediction panels share one path-loss scale and both error panels share one error scale, but the scales differ between figures.

\subsection{Exploratory building-level transfer analysis}
\label{sec:supp-s3-4}

For Task~2 RMSE, WallPath-PI wins four of five buildings, with a building-mean paired advantage of \(0.108\)~dB and an exploratory \(95\%\) cluster interval of \([0.001,\,0.225]\)~dB. Under non-anchor scoring, the advantage is \(0.107\)~dB and its interval, \([-0.001,\,0.223]\)~dB, includes zero. It wins all five buildings in MAE, with an interval of \([0.083,\,0.284]\)~dB, and four in P90 error, with an interval of \([0.072,\,0.530]\)~dB. The corresponding exact two-sided sign tests give \(p=0.375\), \(0.0625\), and \(0.375\) for RMSE, MAE, and P90 error.

For Task~3, WallPath-PI wins all five buildings in RMSE, MAE, and P90 error, with exploratory \(95\%\) cluster intervals of \([0.356,\,0.758]\), \([0.408,\,0.760]\), and \([0.668,\,1.377]\)~dB. Under non-anchor scoring, the RMSE advantage is \(0.550\)~dB with an interval of \([0.354,\,0.760]\)~dB. Each exact two-sided sign test gives \(p=0.0625\), the smallest attainable value with five non-tied buildings, so these analyses describe consistency across the evaluated layouts but are not high-powered population-level inference.

\subsection{Regional diagnostic results}
\label{sec:supp-s3-5}

On Task~2, WallPath-PI improves non-line-of-sight (NLOS), high-wall-count, and free-space RMSE relative to Direct RF but is worse in line-of-sight (LOS) and wall/interface pixels. Its LOS RMSE is \(2.824\)~dB against \(2.268\)~dB for Direct RF, and its wall-region RMSE is \(6.922\) against \(6.751\)~dB. On Task~3, WallPath-PI improves the LOS, NLOS, high-wall-count, and free-space diagnostics. Its wall-region RMSE of \(7.187\)~dB, however, is only \(0.67\%\) below the \(7.235\)~dB of Direct RF. It wins three of five buildings for this diagnostic, and the exploratory cluster interval \([-0.108,\,0.202]\)~dB crosses zero.

\FloatBarrier

\subsection{Measured-data grouped generalization}
\label{sec:supp-s3-6}

Table~\ref{tab:external-grouped-rmse} summarizes the independent measured-data experiment, in which models are trained on the measured data under each split and none is a frozen ICASSP estimator. Direct RF is strongest under the random 80/20 split, with a pooled RMSE of \(6.364\)~dB. When configuration C1 or C2 is withheld, WallPath-RF gives the lowest pooled RMSE at \(6.974\)~dB, followed by WallPath-PI at \(7.040\)~dB and Direct RF at \(7.097\)~dB. These results favor residual prediction under configuration changes within the measured environments, although WallPath-RF is stronger than WallPath-PI in this protocol.

\begin{table}[htbp]
\centering
\caption{Point-level RMSE (dB) on the measured 3.5~GHz data, as mean $\pm$ SD over three seeds. Pooled values weight observations equally, and the macro value weights the three withheld scenarios equally. Bold marks the lowest value in each column.}
\label{tab:external-grouped-rmse}
\setlength{\tabcolsep}{5pt}
\small
\begin{tabular}{lcccc}
\toprule
& Random & Leave-configuration & \multicolumn{2}{c}{Leave-scenario} \\
\cmidrule(lr){2-2}\cmidrule(lr){3-3}\cmidrule(lr){4-5}
Method & Pooled & Pooled & Pooled & Macro \\
\midrule
WallPath-PI & 6.493 $\pm$ 0.124 & 7.040 $\pm$ 0.006 & 10.957 $\pm$ 0.010 & 10.820 $\pm$ 0.005 \\
WallPath-RF & 6.450 $\pm$ 0.117 & \textbf{6.974 $\pm$ 0.005} & 11.100 $\pm$ 0.050 & 10.877 $\pm$ 0.041 \\
Direct RF & \textbf{6.364 $\pm$ 0.195} & 7.097 $\pm$ 0.006 & 10.892 $\pm$ 0.059 & 10.948 $\pm$ 0.050 \\
Direct ExtraTrees & 6.643 $\pm$ 0.174 & 7.148 $\pm$ 0.005 & 11.143 $\pm$ 0.043 & 10.932 $\pm$ 0.040 \\
Multi-wall & 7.059 $\pm$ 0.119 & 7.383 $\pm$ 0.000 & \textbf{10.083 $\pm$ 0.000} & \textbf{10.185 $\pm$ 0.000} \\
Log-distance & 9.997 $\pm$ 0.179 & 10.149 $\pm$ 0.000 & 14.995 $\pm$ 0.000 & 12.890 $\pm$ 0.000 \\
\bottomrule
\end{tabular}
\end{table}

When an entire scenario is withheld, the explicit multi-wall model performs best. Its pooled and macro RMSE are \(10.083\) and \(10.185\)~dB, against \(10.957\) and \(10.820\)~dB for WallPath-PI and \(10.892\) and \(10.948\)~dB for Direct RF. No learned method leads under every protocol, and, as Section~\ref{sec:rq4} of the main text notes, the relative performance of direct, residual, and propagation models changes with the evaluation protocol.

\subsection{Measured-data few-shot adaptation}
\label{sec:supp-s3-7}

Table~\ref{tab:external-fewshot-rmse} reports leave-scenario-out few-shot performance, with all selected target anchors removed from the scored observations. At the \(1\%\) anchor rate, the bias-calibrated multi-wall model gives the lowest pooled RMSE at \(9.036\)~dB, less than \(0.01\)~dB below Direct ExtraTrees with anchors. At \(5\%\) and \(10\%\), Direct ExtraTrees with anchors is strongest, at \(7.882\) and \(7.432\)~dB, against \(8.246\) and \(7.539\)~dB for WallPath-PI. As the anchor rate rises from \(1\%\) to \(10\%\), WallPath-PI improves from \(9.857\) to \(7.539\)~dB and WallPath-RF from \(9.834\) to \(7.590\)~dB. Both residual variants thus gain steadily from target anchors, while the direct ensemble with anchors leads at the two higher rates.

\begin{table}[htbp]
\centering
\caption{Leave-scenario-out few-shot pooled RMSE (dB) on the non-anchor observations of the measured 3.5~GHz data, as mean $\pm$ SD over three anchor selections. Bold marks the lowest value in each column.}
\label{tab:external-fewshot-rmse}
\small
\begin{tabular}{lccc}
\toprule
Method & 1\% anchors & 5\% anchors & 10\% anchors \\
\midrule
WallPath-PI + anchors & 9.857 $\pm$ 0.072 & 8.246 $\pm$ 0.323 & 7.539 $\pm$ 0.064 \\
WallPath-RF + anchors & 9.834 $\pm$ 0.168 & 8.294 $\pm$ 0.272 & 7.590 $\pm$ 0.041 \\
Direct RF + anchors & 9.293 $\pm$ 0.260 & 8.047 $\pm$ 0.287 & 7.557 $\pm$ 0.093 \\
Direct ExtraTrees + anchors & 9.044 $\pm$ 0.191 & \textbf{7.882 $\pm$ 0.203} & \textbf{7.432 $\pm$ 0.062} \\
Bias-calibrated multi-wall & \textbf{9.036 $\pm$ 0.549} & 8.345 $\pm$ 0.011 & 8.275 $\pm$ 0.048 \\
Bias-calibrated log-distance & 9.203 $\pm$ 0.197 & 8.487 $\pm$ 0.106 & 8.482 $\pm$ 0.134 \\
Multi-wall (zero-shot) & 10.083 $\pm$ 0.005 & 10.067 $\pm$ 0.046 & 10.068 $\pm$ 0.034 \\
Log-distance (zero-shot) & 14.974 $\pm$ 0.012 & 15.013 $\pm$ 0.001 & 14.974 $\pm$ 0.083 \\
\bottomrule
\end{tabular}
\end{table}

\section{Target-Anchor Rate and Noise Sensitivity}
\label{sec:supp-robustness}

\subsection{Frozen-source anchor-rate sweep}

Table~\ref{tab:robustness} gives the anchor-rate and noise results summarized in Section~\ref{sec:rq4} of the main text. In its rate rows, the frozen WallPath-PI estimator, trained on Task~1 with \(1\%\) source anchors, is evaluated while the target anchor rate varies among \(0.5\%\), \(1\%\), and \(5\%\). At \(1\%\), the reference is the main transfer evaluation, and comparisons are matched by anchor seed. On Task~3, the \(5\%\) condition was run for seed~11 only (Section~\ref{sec:supp-s4-3}). Because every evaluation uses the same frozen source-trained estimator, the target anchor rate changes the anchor-based calibration and the residual context available to it.

\begin{table}[htbp]
\centering
\caption{Sensitivity of the frozen WallPath-PI model, trained at 1\% anchors, to the target-anchor rate and to zero-mean Gaussian noise on the anchor values. RMSE in dB as mean $\pm$ SD over the $n$ anchor seeds run. $\Delta$ is the change in full-grid RMSE from the 1\%, noise-free reference with the same seeds. Anchors is the median (minimum--maximum) number of target anchors per map.}
\label{tab:robustness}
\small
\setlength{\tabcolsep}{4pt}
\begin{tabular}{lcccccc}
\toprule
Task & Condition & $n$ & Anchors & Full grid & Non-anchor & $\Delta$ (dB) \\
\midrule
\multicolumn{7}{l}{\emph{Target-anchor rate, no added noise}} \\
2 & 0.5\% & 3 & 264 (86--946) & 5.429 $\pm$ 0.021 & 5.441 $\pm$ 0.021 & +0.610 \\
2 & 1\% & 3 & 528 (172--1891) & 4.819 $\pm$ 0.006 & 4.839 $\pm$ 0.006 & ref. \\
2 & 5\% & 3 & 2640 (859--9455) & 3.932 $\pm$ 0.032 & 4.006 $\pm$ 0.033 & $-$0.886 \\
3 & 0.5\% & 3 & 264 (86--946) & 5.946 $\pm$ 0.018 & 5.958 $\pm$ 0.018 & +0.626 \\
3 & 1\% & 3 & 528 (172--1891) & 5.320 $\pm$ 0.018 & 5.340 $\pm$ 0.019 & ref. \\
3 & 5\% & 1 & 2640 (859--9455) & 4.487 & 4.555 & $-$0.812 \\
\midrule
\multicolumn{7}{l}{\emph{Anchor noise standard deviation, 1\% anchors}} \\
2 & 0~dB & 3 & 528 (172--1891) & 4.819 $\pm$ 0.006 & 4.839 $\pm$ 0.006 & ref. \\
2 & 1~dB & 3 & 528 (172--1891) & 4.852 $\pm$ 0.006 & 4.872 $\pm$ 0.006 & +0.034 \\
2 & 2~dB & 3 & 528 (172--1891) & 4.948 $\pm$ 0.007 & 4.966 $\pm$ 0.007 & +0.130 \\
2 & 4~dB & 3 & 528 (172--1891) & 5.275 $\pm$ 0.010 & 5.286 $\pm$ 0.010 & +0.457 \\
3 & 0~dB & 1 & 528 (172--1891) & 5.299 & 5.320 & ref. \\
3 & 1~dB & 1 & 528 (172--1891) & 5.329 & 5.349 & +0.030 \\
3 & 2~dB & 1 & 528 (172--1891) & 5.415 & 5.432 & +0.115 \\
3 & 4~dB & 1 & 528 (172--1891) & 5.713 & 5.724 & +0.414 \\
\bottomrule
\end{tabular}
\end{table}

\begin{table}[tbp]
\centering
\small
\setlength{\tabcolsep}{4pt}
\caption{Number of target anchors on the evaluated maps, given as minimum/median/maximum across distinct maps. Effective rates give the minimum--maximum percentage of valid pixels sampled.}
\label{tab:robustness-anchor-counts}
\begin{tabular}{lcccll}
\toprule
Task & Target rate & Maps/seed & Seeds &
Anchors (min/med/max) & Effective rate (\%) \\
\midrule
2 & 0.5\% & 750 & 3 & 86 / 264 / 946 & 0.500--0.501 \\
2 & 1\% & 750 & 3 & 172 / 528 / 1891 & 1.000--1.003 \\
2 & 5\% & 750 & 3 & 859 / 2640 / 9455 & 5.000--5.003 \\
3 & 0.5\% & 5550 & 3 & 86 / 264 / 946 & 0.500--0.501 \\
3 & 1\% & 5550 & 3 & 172 / 528 / 1891 & 1.000--1.003 \\
3 & 5\% & 5550 & 1 & 859 / 2640 / 9455 & 5.000--5.003 \\
\bottomrule
\end{tabular}
\end{table}

Table~\ref{tab:robustness-anchor-counts} gives the number of anchors behind each nominal target-anchor rate. These counts follow the anchor-selection rule given in Section~\ref{sec:supp-s1-2}, whose 16-anchor minimum never applies to these maps.

\subsection{Synthetic target-anchor noise}

The noise rows of Table~\ref{tab:robustness} evaluate injected anchor noise at standard deviations of \(0\), \(1\), \(2\), and \(4\)~dB, with source and target anchor rates fixed at \(1\%\) and the zero-noise reference matched to the evaluated seeds. Zero-mean Gaussian noise is added only to the target-anchor values. These perturbed values refit the analytic prior and recompute every anchor-dependent feature, including the interpolated and nearest-anchor residuals. Anchor locations and the frozen estimator stay unchanged, and every prediction is scored against the original noise-free dense targets. On Task~3, the noise conditions were run for seed~11 only (Section~\ref{sec:supp-s4-3}). These experiments assess the sensitivity of WallPath-PI, not the relative robustness of the competing methods.

\subsection{Seed coverage of the Task~3 conditions}
\label{sec:supp-s4-3}

Each Task~3 condition evaluates 5550 maps per seed, against 750 for Task~2, so the Task~3 conditions at \(5\%\) anchors and with noise were run for seed~11 only, whereas the Task~3 \(0.5\%\) condition and every Task~2 condition were run with all three seeds. Each noise level uses a single noise realization.

Where three seeds are available, the sensitivity measured with one seed closely matches that of the others. Relative to each seed's own \(1\%\) noise-free result, the change in full-grid RMSE for seeds 11, 22, and 33 is \(+0.626\), \(+0.624\), and \(+0.628\)~dB on Task~3 at \(0.5\%\) anchors and \(+0.466\), \(+0.452\), and \(+0.453\)~dB on Task~2 under \(4\)~dB noise. The largest spread among the three-seed conditions, \(0.056\)~dB, occurs on Task~2 at \(5\%\) anchors (\(-0.920\), \(-0.875\), and \(-0.864\)~dB). This small between-seed spread in the replicated conditions provides context for the seed-11 changes reported for the single-seed Task~3 conditions (\(-0.812\)~dB at \(5\%\) anchors and \(+0.030\), \(+0.115\), and \(+0.414\)~dB under noise), but it does not establish their stability across additional anchor selections or noise realizations.
\FloatBarrier
\section{Building-Clustered Factorial Contrast Analysis}
\label{sec:supp-factorial-statistics}

Section~\ref{sec:rq3} and Table~\ref{tab:factorial-ablation} of the main text report a controlled \(2\times2\) factorial ablation of the prediction base and the residual context, the group of six inputs that carry the anchor residuals. Cells A and B use the multi-wall prediction base and C and D multi-wall plus residual IDW. A and C keep the full feature set, whereas B and D omit the six residual-context inputs. All four configurations still fit their prediction bases to the anchors. Table~\ref{tab:supp-factorial-contrasts} reports the five signed contrasts separately for Tasks~1--3.

\begin{table}[htbp]
\centering
\caption{Signed contrasts of the $2\times2$ ablation (Table~\ref{tab:factorial-ablation} of the main text) at 1\% anchors: differences of per-map RMSE (dB), averaged over matched maps and the three anchor seeds. Cells A and B use the multi-wall base with and without the residual context, and C and D the multi-wall plus residual-IDW base with and without it. Intervals are 95\% building-cluster bootstrap intervals with 20\,000 resamples. Positive buildings and seeds count those with a higher RMSE for the first configuration.}
\label{tab:supp-factorial-contrasts}
\small
\resizebox{\ifdim\width>\textwidth\textwidth\else\width\fi}{!}{%
\begin{tabular}{clcccc}
\toprule
Task & Contrast & Difference (dB) & 95\% interval (dB) & Positive buildings & Positive seeds \\
\midrule
1 & B$-$A & +1.912 & $[1.474, 2.298]$ & 5/5 & 3/3 \\
1 & D$-$C & +0.233 & $[0.096, 0.346]$ & 4/5 & 3/3 \\
1 & A$-$C & +0.056 & $[0.031, 0.080]$ & 5/5 & 3/3 \\
1 & B$-$D & +1.735 & $[1.468, 2.046]$ & 5/5 & 3/3 \\
1 & (B$-$A)$-$(D$-$C) & +1.679 & $[1.391, 1.998]$ & 5/5 & 3/3 \\
2 & B$-$A & +3.489 & $[2.968, 3.858]$ & 5/5 & 3/3 \\
2 & D$-$C & +0.517 & $[0.289, 0.743]$ & 5/5 & 3/3 \\
2 & A$-$C & +0.037 & $[0.025, 0.048]$ & 5/5 & 3/3 \\
2 & B$-$D & +3.009 & $[2.665, 3.353]$ & 5/5 & 3/3 \\
2 & (B$-$A)$-$(D$-$C) & +2.972 & $[2.618, 3.327]$ & 5/5 & 3/3 \\
3 & B$-$A & +5.565 & $[4.617, 6.245]$ & 5/5 & 3/3 \\
3 & D$-$C & +1.026 & $[0.692, 1.360]$ & 5/5 & 3/3 \\
3 & A$-$C & $-$0.009 & $[-0.029, 0.007]$ & 3/5 & 1/3 \\
3 & B$-$D & +4.531 & $[3.721, 5.278]$ & 5/5 & 3/3 \\
3 & (B$-$A)$-$(D$-$C) & +4.540 & $[3.739, 5.273]$ & 5/5 & 3/3 \\
\bottomrule
\end{tabular}
}
\end{table}

\subsection{Interpretation of the signed contrasts}

Each contrast is the RMSE of the first configuration minus that of the second, so positive differences indicate higher error for the first configuration and negative differences favor it. The contrasts B$-$A and D$-$C quantify the effect of jointly removing the six residual-context inputs under the two prediction bases, whereas A$-$C and B$-$D compare prediction bases with the residual-context setting held fixed, and the contrast (B$-$A)$-$(D$-$C) measures the corresponding factorial interaction. These comparisons evaluate the six inputs as a group. They do not identify which individual feature channels are necessary or sufficient, and they do not constitute an anchor-free ablation.

\subsection{Building-clustered uncertainty}

The uncertainty analysis uses the five held-out buildings B21--B25 as resampling clusters, with 20\,000 bootstrap replicates, and the building-level contrast summaries incorporate matched anchor seeds 11, 22, and 33. Resampling complete buildings avoids treating individual receiver pixels or maps as independent physical environments. The reported percentile intervals are exploratory, because five independent buildings are insufficient to support strong distribution-free significance claims. Anchor seeds provide repeatability estimates but do not increase the number of independently held-out buildings. In particular, the Task~3 A$-$C contrast is small and its building-bootstrap interval includes zero, so the modest mean difference between the two full-context prediction bases does not establish an advantage for either configuration. The larger context-removal contrasts provide evidence that the residual context is important within this benchmark. Generalization to different buildings, geometry quality, materials, and measurement conditions requires additional independent environments.
\section{Retrospective Log-Distance Controls}
\label{sec:supp-retrospective-controls}

\subsection{Design}

The log-distance direct ExtraTrees and the log-distance residual learner without explicit wall inputs were completed after all other results were known (Section~\ref{sec:model-selection-history} of the main text). The learner without explicit wall inputs was first run for anchor seed~11 as an exploratory diagnostic of the wall inputs, and its seed-11 results were known when the contrasts were fixed. Seeds 22 and~33 were then added, and the matched direct control was introduced with all three seeds.

The direct control uses the same source maps, \(1\%\) source anchor masks, sampled pixels (at most 1000 from each source map), 25 input features, ExtraTrees settings, and random seed as the log-distance residual learner. It differs only in the regression target, which is the observed path loss instead of the residual of the refitted log-distance prior, and the fitted prior enters as an input but is not added back. Because its anchor-residual inputs still give the direct learner access to the anchor observations, C1 isolates whether the prior is added back, not whether the anchors are used. C2 compares two direct ExtraTrees learners with the same target, source pixels, and tree settings. They differ in their inputs, with 25 log-distance features against 27 multi-wall features whose anchor residuals are taken relative to the multi-wall prior, and in their random seeds. C3--C6 compare the no-wall control with the log-distance residual learner, WallPath-PI, Direct ExtraTrees, and Direct RF.

\subsection{Further metrics and building-level results}

Table~\ref{tab:supp-control-metrics} gives the MAE, P90 absolute error, and mean signed error of the methods in the control analysis. Under transfer, every direct learner in this table underpredicts path loss on average, increasingly from Task~2 to Task~3, whereas every residual learner in it keeps its mean error within 1~dB of zero, and the log-distance residual learner without explicit wall inputs stays within \(0.08\)~dB.

\begin{table}[tbp]
\centering
\caption{MAE, P90 absolute error, and mean signed error (dB) of the methods in the control analysis at 1\% anchors, as mean $\pm$ SD over the three anchor seeds. The mean error is prediction minus truth, so negative values mean underprediction. Table~\ref{tab:transfer-main} of the main text gives the RMSE.}
\label{tab:supp-control-metrics}
\footnotesize
\setlength{\tabcolsep}{6pt}
\begin{tabular}{@{}lccc@{}}
\toprule
Method & Task 1 & Task 2 & Task 3 \\
\midrule
\multicolumn{4}{@{}l}{\emph{Full-grid MAE}} \\
Log-distance prior & 6.009 $\pm$ 0.004 & 8.819 $\pm$ 0.004 & 9.367 $\pm$ 0.001 \\
Direct RF & 1.898 $\pm$ 0.004 & 3.427 $\pm$ 0.006 & 4.314 $\pm$ 0.017 \\
Direct ExtraTrees & 1.908 $\pm$ 0.010 & 4.025 $\pm$ 0.044 & 6.197 $\pm$ 0.111 \\
WallPath-PI & 1.921 $\pm$ 0.006 & 3.254 $\pm$ 0.006 & 3.735 $\pm$ 0.019 \\
Log-distance direct ExtraTrees & 1.743 $\pm$ 0.004 & 4.626 $\pm$ 0.159 & 8.496 $\pm$ 0.338 \\
Log-distance residual ExtraTrees & 1.749 $\pm$ 0.005 & 2.854 $\pm$ 0.004 & 3.034 $\pm$ 0.005 \\
Log-distance residual ExtraTrees, no wall inputs & 1.837 $\pm$ 0.006 & 2.937 $\pm$ 0.007 & 3.065 $\pm$ 0.008 \\
\midrule
\multicolumn{4}{@{}l}{\emph{Non-anchor MAE}} \\
Log-distance prior & 6.009 $\pm$ 0.004 & 8.820 $\pm$ 0.004 & 9.367 $\pm$ 0.001 \\
Direct RF & 1.911 $\pm$ 0.004 & 3.448 $\pm$ 0.006 & 4.334 $\pm$ 0.018 \\
Direct ExtraTrees & 1.921 $\pm$ 0.010 & 4.040 $\pm$ 0.044 & 6.208 $\pm$ 0.110 \\
WallPath-PI & 1.937 $\pm$ 0.006 & 3.277 $\pm$ 0.006 & 3.759 $\pm$ 0.019 \\
Log-distance direct ExtraTrees & 1.754 $\pm$ 0.004 & 4.638 $\pm$ 0.158 & 8.505 $\pm$ 0.338 \\
Log-distance residual ExtraTrees & 1.763 $\pm$ 0.005 & 2.876 $\pm$ 0.004 & 3.058 $\pm$ 0.006 \\
Log-distance residual ExtraTrees, no wall inputs & 1.853 $\pm$ 0.006 & 2.961 $\pm$ 0.007 & 3.091 $\pm$ 0.008 \\
\midrule
\multicolumn{4}{@{}l}{\emph{Full-grid P90 absolute error}} \\
Log-distance prior & 12.126 $\pm$ 0.003 & 17.596 $\pm$ 0.013 & 18.595 $\pm$ 0.003 \\
Direct RF & 4.776 $\pm$ 0.016 & 8.272 $\pm$ 0.009 & 9.803 $\pm$ 0.030 \\
Direct ExtraTrees & 4.781 $\pm$ 0.030 & 9.249 $\pm$ 0.072 & 12.562 $\pm$ 0.137 \\
WallPath-PI & 4.808 $\pm$ 0.016 & 7.978 $\pm$ 0.007 & 8.805 $\pm$ 0.029 \\
Log-distance direct ExtraTrees & 4.460 $\pm$ 0.013 & 9.720 $\pm$ 0.245 & 15.356 $\pm$ 0.367 \\
Log-distance residual ExtraTrees & 4.504 $\pm$ 0.019 & 7.202 $\pm$ 0.007 & 7.512 $\pm$ 0.006 \\
Log-distance residual ExtraTrees, no wall inputs & 4.736 $\pm$ 0.020 & 7.449 $\pm$ 0.008 & 7.638 $\pm$ 0.011 \\
\midrule
\multicolumn{4}{@{}l}{\emph{Non-anchor P90 absolute error}} \\
Log-distance prior & 12.127 $\pm$ 0.002 & 17.597 $\pm$ 0.013 & 18.596 $\pm$ 0.004 \\
Direct RF & 4.798 $\pm$ 0.015 & 8.302 $\pm$ 0.009 & 9.830 $\pm$ 0.030 \\
Direct ExtraTrees & 4.801 $\pm$ 0.030 & 9.277 $\pm$ 0.072 & 12.584 $\pm$ 0.136 \\
WallPath-PI & 4.832 $\pm$ 0.016 & 8.011 $\pm$ 0.007 & 8.836 $\pm$ 0.029 \\
Log-distance direct ExtraTrees & 4.480 $\pm$ 0.013 & 9.748 $\pm$ 0.244 & 15.375 $\pm$ 0.367 \\
Log-distance residual ExtraTrees & 4.527 $\pm$ 0.019 & 7.236 $\pm$ 0.007 & 7.546 $\pm$ 0.006 \\
Log-distance residual ExtraTrees, no wall inputs & 4.760 $\pm$ 0.020 & 7.484 $\pm$ 0.008 & 7.673 $\pm$ 0.011 \\
\midrule
\multicolumn{4}{@{}l}{\emph{Mean error}} \\
Log-distance prior & $-$0.033 $\pm$ 0.013 & $-$0.024 $\pm$ 0.019 & $-$0.022 $\pm$ 0.016 \\
Direct RF & $-$0.139 $\pm$ 0.024 & $-$0.815 $\pm$ 0.031 & $-$2.004 $\pm$ 0.036 \\
Direct ExtraTrees & $-$0.183 $\pm$ 0.030 & $-$2.075 $\pm$ 0.096 & $-$4.916 $\pm$ 0.153 \\
WallPath-PI & 0.006 $\pm$ 0.021 & $-$0.381 $\pm$ 0.016 & $-$0.993 $\pm$ 0.017 \\
Log-distance direct ExtraTrees & $-$0.165 $\pm$ 0.021 & $-$3.239 $\pm$ 0.223 & $-$7.762 $\pm$ 0.386 \\
Log-distance residual ExtraTrees & 0.014 $\pm$ 0.015 & $-$0.106 $\pm$ 0.008 & $-$0.296 $\pm$ 0.012 \\
Log-distance residual ExtraTrees, no wall inputs & 0.007 $\pm$ 0.017 & $-$0.076 $\pm$ 0.008 & $-$0.079 $\pm$ 0.007 \\
\bottomrule
\end{tabular}
\end{table}

Table~\ref{tab:supp-control-contrasts} repeats contrasts C1--C6 for MAE and P90 error. Every MAE and P90 difference has the sign of the corresponding RMSE difference in Table~\ref{tab:contrasts} of the main text, and non-anchor scoring changes these differences by at most \(0.016\)~dB. On the transfer tasks, the building counts equal those for RMSE, except that the MAE improvement from the explicit wall inputs on Task~3 (C3) holds in four of the five buildings and that, for MAE on Task~2, all five buildings favor Direct ExtraTrees on the full inputs in C2. On Task~1, the advantages of the no-wall control over Direct ExtraTrees and Direct RF (C5 and C6) hold in three of the five buildings for both metrics, as does its P90 advantage over WallPath-PI (C4), and these intervals include zero.

\begin{table}[tbp]
\centering
\caption{Contrasts C1--C6 for MAE and P90 absolute error (full-grid scoring) at 1\% anchors, with the conventions of Table~\ref{tab:contrasts} of the main text.}
\label{tab:supp-control-contrasts}
\fontsize{9}{11}\selectfont
\setlength{\tabcolsep}{3.5pt}
\begin{tabular}{@{}ccccccccccc@{}}
\toprule
& \multicolumn{5}{c}{MAE} & \multicolumn{5}{c}{P90 absolute error} \\
\cmidrule(lr){2-6}\cmidrule(l){7-11}
Task & \shortstack{Diff.\\(dB)} & \shortstack{Rel.\\(\%)} & Seeds & Buildings & 95\% interval & \shortstack{Diff.\\(dB)} & \shortstack{Rel.\\(\%)} & Seeds & Buildings & 95\% interval \\
\midrule
\multicolumn{11}{@{}l}{\emph{C1 Log-distance residual ExtraTrees vs log-distance direct ExtraTrees}} \\
1 & $-$0.006 & $-$0.3 & 0/3 & 2/5 & [$-$0.068, 0.069] & $-$0.045 & $-$1.0 & 0/3 & 1/5 & [$-$0.109, 0.052] \\
2 & 1.772 & 38.3 & 3/3 & 5/5 & [1.051, 2.822] & 2.518 & 25.9 & 3/3 & 5/5 & [1.324, 4.065] \\
3 & 5.462 & 64.3 & 3/3 & 5/5 & [4.298, 7.252] & 7.844 & 51.1 & 3/3 & 5/5 & [6.396, 9.837] \\
\addlinespace[3pt]
\multicolumn{11}{@{}l}{\emph{C2 Log-distance direct ExtraTrees vs Direct ExtraTrees}} \\
1 & 0.165 & 8.7 & 3/3 & 5/5 & [0.085, 0.259] & 0.321 & 6.7 & 3/3 & 5/5 & [0.032, 0.682] \\
2 & $-$0.601 & $-$14.9 & 0/3 & 0/5 & [$-$0.991, $-$0.263] & $-$0.471 & $-$5.1 & 0/3 & 1/5 & [$-$0.954, 0.214] \\
3 & $-$2.299 & $-$37.1 & 0/3 & 0/5 & [$-$2.902, $-$1.856] & $-$2.793 & $-$22.2 & 0/3 & 0/5 & [$-$3.259, $-$2.006] \\
\addlinespace[3pt]
\multicolumn{11}{@{}l}{\emph{C3 Log-distance residual ExtraTrees with vs without wall inputs}} \\
1 & 0.088 & 4.8 & 3/3 & 5/5 & [0.055, 0.130] & 0.232 & 4.9 & 3/3 & 5/5 & [0.174, 0.305] \\
2 & 0.083 & 2.8 & 3/3 & 5/5 & [0.043, 0.123] & 0.247 & 3.3 & 3/3 & 5/5 & [0.183, 0.313] \\
3 & 0.031 & 1.0 & 3/3 & 4/5 & [0.001, 0.066] & 0.126 & 1.7 & 3/3 & 5/5 & [0.066, 0.199] \\
\addlinespace[3pt]
\multicolumn{11}{@{}l}{\emph{C4 Log-distance residual ExtraTrees without wall inputs vs WallPath-PI}} \\
1 & 0.084 & 4.4 & 3/3 & 5/5 & [0.039, 0.132] & 0.072 & 1.5 & 3/3 & 3/5 & [$-$0.121, 0.265] \\
2 & 0.317 & 9.7 & 3/3 & 5/5 & [0.198, 0.437] & 0.529 & 6.6 & 3/3 & 5/5 & [0.241, 0.834] \\
3 & 0.670 & 17.9 & 3/3 & 5/5 & [0.469, 0.886] & 1.167 & 13.3 & 3/3 & 5/5 & [0.771, 1.563] \\
\addlinespace[3pt]
\multicolumn{11}{@{}l}{\emph{C5 Log-distance residual ExtraTrees without wall inputs vs Direct ExtraTrees}} \\
1 & 0.071 & 3.7 & 3/3 & 3/5 & [$-$0.026, 0.177] & 0.044 & 0.9 & 3/3 & 3/5 & [$-$0.225, 0.382] \\
2 & 1.088 & 27.0 & 3/3 & 5/5 & [0.659, 1.691] & 1.800 & 19.5 & 3/3 & 5/5 & [0.667, 3.180] \\
3 & 3.132 & 50.5 & 3/3 & 5/5 & [2.341, 4.331] & 4.924 & 39.2 & 3/3 & 5/5 & [3.443, 6.682] \\
\addlinespace[3pt]
\multicolumn{11}{@{}l}{\emph{C6 Log-distance residual ExtraTrees without wall inputs vs Direct RF}} \\
1 & 0.060 & 3.2 & 3/3 & 3/5 & [$-$0.035, 0.155] & 0.040 & 0.8 & 3/3 & 3/5 & [$-$0.201, 0.316] \\
2 & 0.491 & 14.3 & 3/3 & 5/5 & [0.330, 0.652] & 0.823 & 9.9 & 3/3 & 5/5 & [0.387, 1.239] \\
3 & 1.249 & 29.0 & 3/3 & 5/5 & [0.923, 1.585] & 2.165 & 22.1 & 3/3 & 5/5 & [1.533, 2.768] \\
\bottomrule
\end{tabular}
\end{table}

Table~\ref{tab:supp-control-buildings} gives the RMSE differences of C1--C6 by building and by anchor seed. Every seed-level difference has the sign of the corresponding mean. On both transfer tasks, C1 and C3--C6 are positive in all five buildings. On Task~1, B24 is the only building that favors the residual target in C1, and B23 is the only building in which WallPath-PI and the two direct ensembles are more accurate than the no-wall control (C4--C6). C2 is positive in every building on Task~1 and negative in every building on Task~3, and on Task~2 only B25 favors log-distance direct ExtraTrees.

\begin{table}[tbp]
\centering
\caption{RMSE differences (dB) of contrasts C1--C6 at 1\% anchors by building, averaged over its maps and the three anchor seeds, and by anchor seed, averaged over all maps. Positive values favor the candidate (Table~\ref{tab:contrasts} of the main text).}
\label{tab:supp-control-buildings}
\footnotesize
\setlength{\tabcolsep}{6pt}
\begin{tabular}{llcccccccc}
\toprule
& & \multicolumn{5}{c}{Building} & \multicolumn{3}{c}{Anchor seed} \\
\cmidrule(lr){3-7}\cmidrule(lr){8-10}
Contrast & Task & B21 & B22 & B23 & B24 & B25 & 11 & 22 & 33 \\
\midrule
C1 Residual vs direct target & 1 & $-$0.089 & $-$0.041 & $-$0.039 & 0.087 & $-$0.029 & $-$0.026 & $-$0.015 & $-$0.026 \\
 & 2 & 3.840 & 0.728 & 1.818 & 1.127 & 1.105 & 1.601 & 1.902 & 1.667 \\
 & 3 & 8.917 & 4.074 & 5.485 & 4.650 & 4.745 & 5.396 & 5.938 & 5.389 \\
\midrule
C2 Log-distance vs full inputs, direct & 1 & 0.325 & 0.188 & 0.051 & 0.045 & 0.569 & 0.225 & 0.239 & 0.243 \\
 & 2 & $-$1.100 & $-$0.231 & $-$0.807 & $-$0.560 & 0.215 & $-$0.424 & $-$0.646 & $-$0.420 \\
 & 3 & $-$3.191 & $-$2.005 & $-$2.514 & $-$2.322 & $-$1.512 & $-$2.240 & $-$2.627 & $-$2.060 \\
\midrule
C3 With vs without wall inputs & 1 & 0.222 & 0.138 & 0.098 & 0.073 & 0.109 & 0.125 & 0.131 & 0.129 \\
 & 2 & 0.207 & 0.173 & 0.103 & 0.073 & 0.104 & 0.129 & 0.133 & 0.134 \\
 & 3 & 0.147 & 0.077 & 0.018 & 0.007 & 0.061 & 0.058 & 0.066 & 0.061 \\
\midrule
C4 No-wall residual vs WallPath-PI & 1 & 0.259 & 0.174 & $-$0.022 & 0.108 & 0.348 & 0.178 & 0.172 & 0.171 \\
 & 2 & 0.624 & 0.226 & 0.280 & 0.210 & 0.631 & 0.396 & 0.390 & 0.397 \\
 & 3 & 1.106 & 0.421 & 0.774 & 0.501 & 0.978 & 0.742 & 0.770 & 0.756 \\
\midrule
C5 No-wall residual vs Direct ExtraTrees & 1 & 0.014 & 0.009 & $-$0.087 & 0.058 & 0.431 & 0.074 & 0.092 & 0.089 \\
 & 2 & 2.532 & 0.324 & 0.908 & 0.494 & 1.217 & 1.048 & 1.123 & 1.114 \\
 & 3 & 5.579 & 1.992 & 2.953 & 2.321 & 3.172 & 3.098 & 3.244 & 3.268 \\
\midrule
C6 No-wall residual vs Direct RF & 1 & 0.025 & 0.032 & $-$0.076 & 0.109 & 0.391 & 0.092 & 0.102 & 0.094 \\
 & 2 & 0.792 & 0.158 & 0.598 & 0.295 & 0.670 & 0.504 & 0.507 & 0.497 \\
 & 3 & 1.798 & 0.702 & 1.697 & 1.011 & 1.331 & 1.302 & 1.328 & 1.295 \\
\bottomrule
\end{tabular}
\end{table}

\end{document}